\documentclass[
reprint,
twocolumn,
superscriptaddress,
nofootinbib,
aps,
prx,
nobalancelastpage,
10pt
]{revtex4-2}
\usepackage[T1]{fontenc}
\usepackage{newtxtext}
\usepackage{array}
\usepackage{amsmath}
\usepackage{amssymb}
\usepackage{bm}
\usepackage{mathtools}
\usepackage{bbm}
\usepackage{physics}
\usepackage{graphicx}
\usepackage{here}
\usepackage{dcolumn}
\usepackage{makecell}
\usepackage{hyperref}
\usepackage{xcolor}
\usepackage{ascmac}
\usepackage{appendix}

\hypersetup{
setpagesize=false,
bookmarksnumbered=true,
bookmarksopen=true,
colorlinks=true,
linkcolor=blue,
citecolor=blue,
urlcolor=magenta,
}

\DeclareMathOperator*{\argmax}{arg\,max}

\begin{document}

\preprint{APS/123-QED}

\title{Excess--Rotational--Topological Decomposition of Entropy Production on Riemannian Manifolds}

\author{Kaito Tojo}
\email{
    tojo@noneq.t.u-tokyo.ac.jp
}
\affiliation{
    Department of Applied Physics, The University of Tokyo, 7-3-1 Hongo, Bunkyo-ku, Tokyo 113-8656, Japan
}

\author{Rihito Nagase}
\affiliation{
    Department of Applied Physics, The University of Tokyo, 7-3-1 Hongo, Bunkyo-ku, Tokyo 113-8656, Japan
}

\author{Shintaro Ae}
\affiliation{
    Physical and Theoretical Chemistry Laboratory, University of Oxford, South Parks Road, Oxford OX1 3QZ, United Kingdom
}

\author{Takahiro Sagawa}
\affiliation{
    Department of Applied Physics, The University of Tokyo, 7-3-1 Hongo, Bunkyo-ku, Tokyo 113-8656, Japan
}
\affiliation{
    Quantum-Phase Electronics Center (QPEC), The University of Tokyo, 7-3-1 Hongo, Bunkyo-ku, Tokyo 113-8656, Japan
}
\affiliation{
    Inamori Research Institute for Science (InaRIS), Kyoto-shi, Kyoto 600-8411, Japan
}

\author{Shoki Sugimoto}
\affiliation{
    Department of Applied Physics, The University of Tokyo, 7-3-1 Hongo, Bunkyo-ku, Tokyo 113-8656, Japan
}
\affiliation{
    Nonequilibrium Quantum Statistical Mechanics RIKEN Hakubi Research Team, RIKEN Pioneering Research Institute (PRI), Wako, Saitama 351-0198, Japan
}


\begin{abstract}
    Entropy production, which quantifies the dissipation and irreversibility of thermodynamic processes, is known to split into two nonnegative contributions of distinct physical origin.
    One is the excess entropy production, associated with nonstationary dynamics, and the other is the housekeeping entropy production, associated with the breaking of detailed balance.
    While this decomposition for Langevin dynamics is well established, how the topology of the state space constrains and decomposes the dissipation has remained unexplored, especially beyond the steady state.
    Here, we formulate the housekeeping--excess decomposition of the entropy production rate for overdamped Langevin dynamics on Riemannian manifolds.
    Our main result is that the housekeeping part itself splits orthogonally into two nonnegative contributions: a rotational part, describing local circulation, and a topological part, governed by the global circulation along noncontractible cycles.
    For closed manifolds, the number of independent topological contributions equals the first Betti number, and the topological part vanishes identically when the manifold is topologically trivial.
    The decomposition holds for nonstationary states as well as in the steady state,
    and we extend it to noncompact manifolds and manifolds with boundary.
    We then illustrate the excess--rotational--topological decomposition on a torus and on a plane with a hole.
    Two consequences follow.
    First, the topological part decomposes into contributions from independent cycles, each given by a product of a cycle affinity and a cycle current, in analogy with Schnakenberg's network theory for discrete systems.
    Second, the orthogonality of the decomposition refines the thermodynamic uncertainty relation into a joint constraint on the excess, rotational, and topological currents, so that a nonvanishing topological current with finite fluctuations certifies strictly positive topological dissipation.
    It also provides a way to estimate the topological dissipation from the current statistics in the steady state.
\end{abstract}

\maketitle
\section{Introduction}\label{sec:Introduction}
Stochastic thermodynamics provides a framework for quantifying dissipation in small systems driven out of equilibrium~\cite{Sekimoto_book_2010, Seifert2012-wr}.
Although stochastic thermodynamics of Langevin systems has mostly been developed in Euclidean space,
it has also been extended to curved space~\cite{Graham1977-ro, van-Kampen1986-kv, Polettini2013-gj, Birrell2017-rs, Ding2020-xl, Ding2022-ut, Nakamura2024-ru, Cai2024-oe, Diosi2024-se, Nemeth2025-jj, Miller2025-hl, Nagase2026-px} and curved spacetime~\cite{Debbasch2004-ze, Dunkel2005-ok, Dunkel2005-qr, Pal2020-pk, Cai2023-tl, Cai2023-lf}, using methods from differential geometry~\cite{Nakahara_book_2003}.
These developments are motivated by real systems with nontrivial geometry and by the question of how geometry constrains thermodynamic quantities.
Such a nontrivial geometry arises when the configuration space is a curved submanifold of a higher-dimensional space, or when the diffusion tensor is nontrivial.
The former case includes Brownian motion on curved surfaces, such as cell membranes~\cite{Reister-Gottfried2007-hl, Naji2007-rl, Quemeneur2014-hq}.
The latter case includes systems with multiplicative noise~\cite{Volpe2016-ef} or hydrodynamic interactions~\cite{Bolintineanu2014-lw}, and anisotropic particles~\cite{Han2006-pm}.

Beyond its local geometry, the state space can have a nontrivial global topology, even when it is flat.
Examples include the rotation angles of coupled rotary motors~\cite{Lathouwers2020-qp}, systems with periodic boundary conditions, and colloidal particles in spaces with defects~\cite{Mahault2022-cc}.
In such spaces, probability currents can wind around noncontractible cycles.
However, only a few studies have addressed the topological aspects of stochastic thermodynamics~\cite{Qian1999-se, Chernyak2009-uu, Mahault2022-cc, O-Byrne2024-cf},
and how the topology of the state space contributes to the entropy production has remained unclear.

To this end, we decompose the entropy production so as to isolate its topological contribution.
Among the decompositions of the entropy production into physically distinct contributions~\cite{Schnakenberg1976-qu, Esposito2012-os, Horowitz2014-jo, Lynn2022-we, Sekizawa2024-mw},
the housekeeping--excess decomposition separates the housekeeping part, which keeps the system out of equilibrium by breaking detailed balance, from the excess part, associated with the system's dynamics~\cite{Oono1998-rw, Hatano2001-me, Speck2005-nw, Esposito2007-kq, Komatsu2008-jn, Esposito2010-so, Esposito2010-ns, Van-den-Broeck2010-og, Sagawa2011-wc,Maes2014-qx, Kobayashi2022-lc, Yoshimura2023-zh,Yoshimura2024-lq,Nagayama2025-ew,Kolchinsky2026-ai, Sireci2026-wp}.
Two representative examples are the Hatano--Sasa decomposition~\cite{Hatano2001-me}, also known as the adiabatic--nonadiabatic decomposition~\cite{Esposito2010-ns}, and the Maes--Neto\v{c}n\'{y} decomposition~\cite{Maes2014-qx}.
For overdamped Langevin systems in Euclidean space, both have been established,
and have been shown to be orthogonal decompositions with respect to a natural inner product, providing a clear geometric interpretation~\cite{Dechant2022-al, Dechant2022-tr, Nagase2026-bn}.

In the accompanying letter~\cite{accompanying_letter}, we establish a decomposition of the entropy production rate (EPR) into excess, rotational, and topological parts on closed Riemannian manifolds, which is referred to there as the topological decomposition.
In this paper, we call it the excess--rotational--topological decomposition to make all three components explicit, provide the full details, and extend it to noncompact manifolds and manifolds with boundary.
We also show that the topological EPR can be decomposed into contributions from independent noncontractible cycles.
We first formulate the orthogonal housekeeping--excess decomposition on general Riemannian manifolds, focusing on the Maes--Neto\v{c}n\'{y} decomposition.
The housekeeping part leaves the system's instantaneous state unchanged,
while the excess part arises from the gradient of a scalar potential and accounts for the time evolution of the system.
We then show that the housekeeping part splits further into two mutually orthogonal contributions,
which we call the rotational and topological parts.
The rotational part consists of local circulation, whereas the topological part is free of local circulation and circulates only around noncontractible cycles.
On closed manifolds, this decomposition follows from the weighted Hodge decomposition theorem~\cite{Witten1982-cy, Warner_book_1983, Bueler1999-zc}, in which the probability density acts as a weight, and the number of independent topological components equals the first Betti number.
On noncompact manifolds or manifolds with boundary, where the harmonic part of the Hodge decomposition no longer corresponds directly to the topology,
we characterize the topological part by projecting the housekeeping velocity onto the topologically relevant space.
This characterization detects the reduced $L^2$ cohomology rather than the de Rham cohomology, so that the excess--rotational--topological decomposition detects the topology relevant to the EPR.
The topology in the sense of the reduced $L^2$ cohomology fixes the number of independent components, whereas their magnitudes depend on the density, the diffusion tensor, and the external force.

The topological EPR arises from currents winding around some noncontractible cycle, which exist when the first de Rham cohomology is nontrivial.
In analogy with Schnakenberg's network theory for discrete systems~\cite{Schnakenberg1976-qu}, we decompose the topological EPR into contributions from homologically independent cycles, each given by the product of a cycle affinity and a cycle current.
The decomposition of the topological EPR holds for steady states as well as for nonstationary states.
In contrast to networks, where every independent cycle contributes, only noncontractible cycles contribute.
Here, contractible circulation is absorbed into the rotational part.

As an application, we refine the thermodynamic uncertainty relation (TUR)~\cite{Barato2015-ub, Gingrich2016-zd, Horowitz2020-jz}, which bounds the EPR from below with the relative fluctuation of a current.
The TUR not only provides a crucial insight into nonequilibrium processes but has also found applications such as the trade-off between power and efficiency of heat engines~\cite{Shiraishi2016-mm, Pietzonka2018-gb}, and the estimation of the EPR from experimentally accessible current statistics~\cite{Gingrich2017-ly, Li2019-sx, Manikandan2020-sk, Van-Vu2020-yn, Otsubo2020-fb, Otsubo2022-yv, Das2026-ff}.
Extending the projective TUR of Ref.~\cite{Kamijima2023-ty}, we derive a short-time TUR that jointly constrains the three components of the EPR through the corresponding components of a current.
In the steady state, a nonzero mean current without local circulation and with finite fluctuations thus certifies, and quantitatively bounds, the topological EPR.
The bound becomes tight upon optimization over closed one-forms.
We provide a concrete example of this achievability where the statistics of the angular displacement yield the topological EPR exactly.

This paper is organized as follows.
In Sec.~\ref{sec:Setup}, we introduce the overdamped Langevin system on Riemannian manifolds and the EPR.
In Sec.~\ref{sec:Housekeeping_excess_decomposition_of_EPR}, we establish the housekeeping--excess decomposition of the EPR on a Riemannian manifold that may be noncompact or have a boundary.
In Sec.~\ref{sec:Topological_decomposition_of_EPR_closed_manifolds}, we further decompose the housekeeping part into rotational and topological parts on closed manifolds, thereby establishing an excess--rotational--topological decomposition of the EPR.
We also illustrate the decomposition on a two-dimensional flat torus.
In Sec.~\ref{sec:Topological_decomposition_EPR_general_case}, we extend the excess--rotational--topological decomposition to noncompact manifolds or manifolds with boundary, illustrating the decomposition on a two-dimensional flat space with a hole.
In Sec.~\ref{sec:Cycle_decomposition}, we further decompose the topological EPR into contributions from independent noncontractible cycles.
In Sec.~\ref{sec:Projective_TUR}, we derive the projective TUR by projecting the current onto each component.
We also discuss the possibility of using the projective TUR to infer the topological EPR from the current statistics.
In Sec.~\ref{sec:Summary_and_Outlook}, we summarize our results and discuss future directions.
While the main text focuses on the Maes--Neto\v{c}n\'{y} decomposition,
in Appendix~\ref{sec:general_topological_decomposition_of_EPR}, we also discuss the Hatano--Sasa decomposition and general decompositions in which the housekeeping velocity leaves some reference state invariant.

\section{Setup}\label{sec:Setup}
In this section, we describe our setup and introduce the EPR on Riemannian manifolds.
We consider an overdamped Langevin system on a $d$-dimensional manifold $M$.
We assume that $M$ is smooth, orientable, and connected, possibly with boundary, but not necessarily compact.
The position of the particle is denoted by $x \in M$, and we use local coordinates $x^{\mu}$.
The system is driven by an external force $F_{\mu}$, which can be decomposed into conservative and nonconservative parts as $F_{\mu} = - \partial_{\mu} U + f_{\mu}^{\mathrm{nc}}$.
The external force may be time-dependent, but we suppress the time argument for notational simplicity.
The mobility tensor is denoted by $K^{\mu \nu}$, and the symmetric and positive-definite diffusion tensor is denoted by $D^{\mu \nu}$.
If the system is in contact with a single heat bath at temperature $T$ satisfying the fluctuation--dissipation relation,
the mobility tensor and the diffusion tensor are related by $D^{\mu \nu} = k_{\mathrm{B}} T K^{\mu \nu}$, where $k_{\mathrm{B}}$ is the Boltzmann constant.
However, we do not assume this relation in what follows.
Throughout the paper, we employ the Einstein summation convention for repeated upper and lower indices.

For overdamped Langevin systems, a natural Riemannian metric on $M$ for quantifying irreversibility is the inverse diffusion tensor $(D^{-1})_{\mu \nu}$ defined by $D^{\mu \lambda} (D^{-1})_{\lambda \nu}= \delta^{\mu}{}_{\nu}$ (see Eq.~\eqref{eq:EPR})~\cite{Graham1977-ro, Polettini2013-gj, Diosi2024-se, Nakamura2024-ru}.
Even when $M$ is a priori equipped with a different Riemannian metric $g_{\mu \nu}$, the setting can always be reduced to one with metric $(D^{-1})_{\mu \nu}$, with a corresponding redefinition of the probability density and drift (see Appendix~\ref{sec:Fokker--Planck_equation_different_volume_element} for details).
The volume element associated with $(D^{-1})_{\mu\nu}$ is given by $\mathrm{dvol}_{D^{-1}} \coloneq \sqrt{\abs{D^{-1}}}\, \prod_{\mu} \dd x^{\mu}$ with $\abs{D^{-1}} \coloneq \det[((D^{-1})_{\mu \nu})]$.
While the coordinate volume element $\prod_{\mu} \dd x^{\mu}$ and the determinant $\abs{D^{-1}}$ depend on the choice of coordinates, their combination $\mathrm{dvol}_{D^{-1}}$ does not.
We then write the probability density of the particle's position at time $t$ as $\rho_t(x)$.
We assume $\rho_t > 0$ for all $x \in M$ and all $t$.
The time evolution of the probability density is described by the Fokker--Planck equation:
\begin{equation}
    \partial_t \rho_t = - \nabla_{\mu} (v^{\mu} \rho_t),\quad v^{\mu} = K^{\mu \nu} F_{\nu} - D^{\mu \nu} \nabla_{\nu} \ln \rho_t,
    \label{eq:Fokker--Planck}
\end{equation}
where $v^{\mu}$ is the mean local velocity and $\nabla_{\mu}$ is the covariant derivative associated with the metric $(D^{-1})_{\mu \nu}$.
The covariant derivative of a tensor field $T^{\nu_1 \ldots \nu_m}{}_{\lambda_1 \ldots \lambda_n}$ is given by $\nabla_{\mu} T^{\nu_1 \ldots \nu_m}{}_{\lambda_1 \ldots \lambda_n} = \partial_{\mu} T^{\nu_1 \ldots \nu_m}{}_{\lambda_1 \ldots \lambda_n} + \sum_{i=1}^m \Gamma^{\nu_i}_{\mu \rho} T^{\nu_1 \ldots \rho \ldots \nu_m}{}_{\lambda_1 \ldots \lambda_n} - \sum_{j=1}^n \Gamma^{\rho}_{\mu \lambda_j} T^{\nu_1 \ldots \nu_m}{}_{\lambda_1 \ldots \rho \ldots \lambda_n}$,
where $\Gamma^{\nu}_{\mu \rho} = \frac{1}{2} D^{\nu \sigma} (\partial_{\mu} (D^{-1})_{\rho \sigma} + \partial_{\rho} (D^{-1})_{\mu \sigma} - \partial_{\sigma} (D^{-1})_{\mu \rho})$ is the Christoffel symbol.
If $M$ has a boundary, we impose the no-flux boundary condition $n_{\mu} v^{\mu} = 0$ on $\partial M$, with $n_{\mu}$ being the outward normal vector to the boundary.
If $M$ is noncompact, we also assume that the probability $\rho_t\, \mathrm{dvol}_{D^{-1}}$ and the probability current decay sufficiently rapidly at infinity.

The EPR for overdamped Langevin systems is given by~\cite{Van-den-Broeck2010-og, Miller2025-hl}
\begin{equation}
    \sigma = \int_M v^{\mu} (D^{-1})_{\mu \nu} v^{\nu} \rho_t\, \mathrm{dvol}_{D^{-1}}.
    \label{eq:EPR}
\end{equation}
If the heat baths satisfy the local detailed balance condition, the EPR can be identified with the rate of thermodynamic entropy production, in units of the Boltzmann constant $k_{\mathrm{B}}$~\cite{Esposito2010-ns, Van-den-Broeck2010-og}.
The EPR is nonnegative because $(D^{-1})_{\mu \nu}$ is positive definite,
which is consistent with the second law of thermodynamics.
We note that the EPR can be written as the squared norm $\|v\|_{\rho_t}^2$ with respect to the inner product:
\begin{equation}
    \langle u, w\rangle_{\rho_t} \coloneq \int_{M} u^{\mu} (D^{-1})_{\mu \nu} w^{\nu} \rho_t\, \mathrm{dvol}_{D^{-1}}.
    \label{eq:inner_product}
\end{equation}
This structure is crucial for the decomposition of the EPR as we will see below,
since the inner product~\eqref{eq:inner_product} determines orthogonality.
Throughout this paper, we restrict ourselves to the physically relevant case in which the EPR is finite.
All closures and orthogonal projections are taken in the space of vector fields with finite norm $\|v\|_{\rho_t} < \infty$.

\section{Housekeeping--excess decomposition of the EPR}\label{sec:Housekeeping_excess_decomposition_of_EPR}
In this section, we formulate the housekeeping--excess decomposition of the EPR on Riemannian manifolds.
The EPR can be decomposed into two physically distinct contributions:
one associated with the nonequilibrium currents that leave a reference probability density unchanged,
and the other not attributable to such currents.
Housekeeping--excess decompositions separate these two contributions orthogonally, relative to a chosen reference density~\cite{Dechant2022-al,Dechant2022-tr}.
The Maes--Neto\v{c}n\'{y} decomposition takes the instantaneous density $\rho_t$ itself as the reference state~\cite{Maes2014-qx},
whereas the Hatano--Sasa decomposition takes the instantaneous steady state~\cite{Hatano2001-me}.
Although these decompositions and their variational expressions~\cite{Dechant2022-tr, Dechant2022-al} have been formulated for Euclidean space,
they generalize straightforwardly to Riemannian manifolds.

In the main text, we focus on the Maes--Neto\v{c}n\'{y} decomposition, for which the relation between the dynamics of $\rho_t$ and the decomposition is more direct.
The Hatano--Sasa decomposition is covered in Appendix~\ref{sec:general_topological_decomposition_of_EPR},
where we extend the housekeeping--excess decomposition and the excess--rotational--topological decomposition in the next section to a general reference distribution.

\begin{figure}[t]
    \centering
    \includegraphics[width = \linewidth]{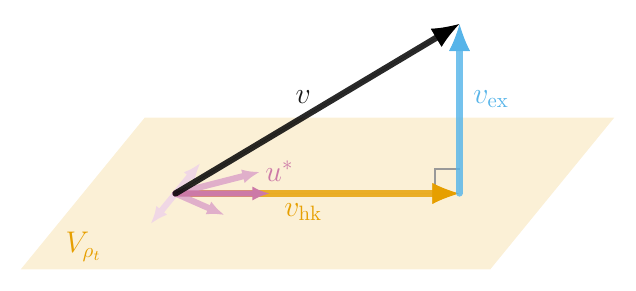}
    \caption{Schematic illustration of the housekeeping--excess decomposition of the EPR.
    The purple arrows represent normalized trial vectors $u\in V_{\rho_t}$ in the variational problem~\eqref{eq:housekeeping_EPR_variational}.
    For $v_{\mathrm{hk}} \neq 0$, a maximizer is given by $u^* = v_{\mathrm{hk}}/\|v_{\mathrm{hk}}\|_{\rho_t}$.}
    \label{fig:Schematic_Vector_Decomposition_Optimization}
\end{figure}

In the Maes--Neto\v{c}n\'{y} decomposition, the housekeeping mean local velocity leaves $\rho_t$ unchanged.
Accordingly, we introduce the space of housekeeping mean local velocities by $V_{\rho_t} \coloneq \left\{ u \mid \nabla_\mu(u^\mu \rho_t)=0 \right\}$.
If $M$ has a boundary, the no-flux condition $n_\mu u^\mu=0$ is imposed, where $n_\mu$ denotes the outward normal vector to the boundary $\partial M$.
The Maes--Neto\v{c}n\'{y} housekeeping velocity $v_{\mathrm{hk}}$ is then defined as the orthogonal projection of $v$ onto the closure of $V_{\rho_t}$, denoted by $\overline{V}_{\rho_t}$, with respect to the inner product~\eqref{eq:inner_product} (see Fig.~\ref{fig:Schematic_Vector_Decomposition_Optimization} for a schematic illustration):
\begin{equation}
    v_{\mathrm{hk}} = \langle v, u^* \rangle_{\rho_t} u^*\quad \text{with}\quad u^* \in \argmax_{\substack{u \in \overline{V}_{\rho_t},\\ \|u\|_{\rho_t} \leq 1}} \langle u, v \rangle_{\rho_t}.
    \label{eq:housekeeping_velocity}
\end{equation}
The housekeeping EPR then admits the following variational expression~\cite{Dechant2022-tr}:
\begin{equation}
     \sigma_{\mathrm{hk}} \coloneq \|v_{\mathrm{hk}}\|_{\rho_t}^2 = \sup_{\substack{u \in V_{\rho_t},\, \|u\|_{\rho_t} \leq 1}} \langle u, v \rangle_{\rho_t}^2.
     \label{eq:housekeeping_EPR_variational}
\end{equation}

The excess mean local velocity is then identified as the residual, $v_{\mathrm{ex}} \coloneq v - v_{\mathrm{hk}}$.
Definition~\eqref{eq:housekeeping_velocity} implies that the excess velocity is orthogonal to the housekeeping velocity.
Consequently, the EPR decomposes as
\begin{equation}
    \sigma = \sigma_{\mathrm{ex}} + \sigma_{\mathrm{hk}},
\end{equation}
where the excess EPR is given by $\sigma_{\mathrm{ex}} = \| v_{\mathrm{ex}}\|_{\rho_t}^2$.
The orthogonal projection in Eq.~\eqref{eq:housekeeping_velocity} also yields an equivalent variational characterization of the excess EPR as the minimum dissipation required to realize the instantaneous evolution of the probability density~\cite{Dechant2022-tr}.
At fixed $\rho_t$ and $\partial_t\rho_t$, the excess EPR equals the minimum dissipation over all velocity fields that generate the prescribed dynamics:
\begin{align}
    \begin{split}
        \sigma_{\mathrm{ex}} &= \inf_{-\nabla_{\mu} (w^{\mu} \rho_t) = \partial_t\rho_t} \| w \|_{\rho_t}^2\\
                             &= \inf_{\substack{\nabla_{\mu} (w^{\mu} \rho_t) = \nabla_{\mu} (v^{\mu} \rho_t)}} \| w \|_{\rho_t}^2.
    \end{split}
\end{align}
The admissible fields have finite $\rho_t$-weighted norm and satisfy the same no-flux condition as $v$ when a boundary is present.

This minimization is equivalent to the instantaneous form of the Benamou--Brenier formula~\cite{Benamou2000-kx} from the quadratic optimal transport problem, with the transport cost measured by the metric $(D^{-1})_{\mu \nu}$~\cite{Aurell2012-ua, Nakazato2021-lj, Dechant2022-tr}:
\begin{equation}
    \sigma_{\mathrm{ex}} = \lim_{\Delta t \to 0} \frac{\mathcal{W}_2^2(\rho_t, \rho_{t+\Delta t})}{\Delta t^2},
\end{equation}
where $\mathcal{W}_2(\rho_t, \rho_{t+\Delta t})$ is the 2-Wasserstein distance between probability densities $\rho_t$ and $\rho_{t+\Delta t}$.

As shown in Appendix~\ref{sec:orthogonal_complement_of_V_rho_t}, the excess velocity belongs to the closure of $D \operatorname{Im} \dd_0 \coloneq \{ w \mid w^\mu = D^{\mu\nu}\partial_\nu\phi, \exists \phi \}$, where $\dd_0$ denotes the exterior derivative acting on scalar functions (see Fig.~\ref{fig:Topological_Decomposition}).
In addition, the housekeeping velocity satisfies $\langle v_{\mathrm{hk}}, D\,\dd_0\phi\rangle_{\rho_t}=0$ for all $\phi$.

\subsection{Relation to the Helmholtz decomposition}
The housekeeping--excess decomposition is closely related to the weighted Helmholtz decomposition of vector fields in three-dimensional Euclidean space with $D^{\mu \nu} = D \delta^{\mu \nu}$, where $D$ is a constant and $\delta^{\mu \nu}$ is the Kronecker delta~\cite{Nakazato2021-lj}.
In this section only, we use vector-calculus notation: $\bm{v} = (v^1, v^2, v^3)^{\top}$ and $\nabla = (\partial_1, \partial_2, \partial_3)^{\top}$.
Since the housekeeping mean local velocity satisfies $\nabla \cdot (\bm{v}_{\mathrm{hk}} \rho_t) = 0$, there exists a vector potential $\bm{A}$ with
\begin{equation}
    \bm{v}_{\mathrm{hk}} \rho_t = \nabla \times \bm{A}.
\end{equation}
Thus the housekeeping velocity carries circulating probability currents that do not change the probability density.
Similarly, $\bm{v}_{\mathrm{ex}} = \nabla \phi$ for some scalar potential $\phi$ by the general result above.
We absorb the constant $D$ into $\phi$.
Thus, the mean local velocity can be decomposed as
\begin{equation}
    \bm{v} = \underbrace{\nabla \phi}_{\text{excess}} + \underbrace{\frac{1}{\rho_t} \nabla \times \bm{A}}_{\text{housekeeping}}.
    \label{eq:Helmholtz_decomposition_v}
\end{equation}
We note that Eq.~\eqref{eq:Helmholtz_decomposition_v} is not the ordinary Helmholtz decomposition into a gradient and a curl but a weighted version, since the orthogonality is defined using $\rho_t$ in Eq.~\eqref{eq:inner_product}.

\section{Excess--rotational--topological decomposition of the EPR: closed manifolds}\label{sec:Topological_decomposition_of_EPR_closed_manifolds}
In this section, we establish an excess--rotational--topological decomposition of the EPR by further decomposing the housekeeping part for topologically nontrivial manifolds.
We divide the discussion into two cases: closed manifolds in Sec.~\ref{sec:Topological_decomposition_of_EPR_closed_manifolds} and noncompact manifolds or manifolds with boundary in Sec.~\ref{sec:Topological_decomposition_EPR_general_case}.
The reason for this separate treatment is that while the weighted Helmholtz--Hodge decomposition~\cite{Warner_book_1983, Bueler1999-zc} directly yields the result in the former case, incorporating the latter case into a unified framework requires a more general formulation to extract the topological contribution to the EPR, as discussed in Sec.~\ref{sec:Topological_decomposition_EPR_general_case}.

\subsection{Excess--rotational--topological decomposition of the EPR}\label{subsec:excess_rotational_topological_decomposition_for_closed_manifolds}
\begin{figure*}
    \centering
    \includegraphics[width=\linewidth]{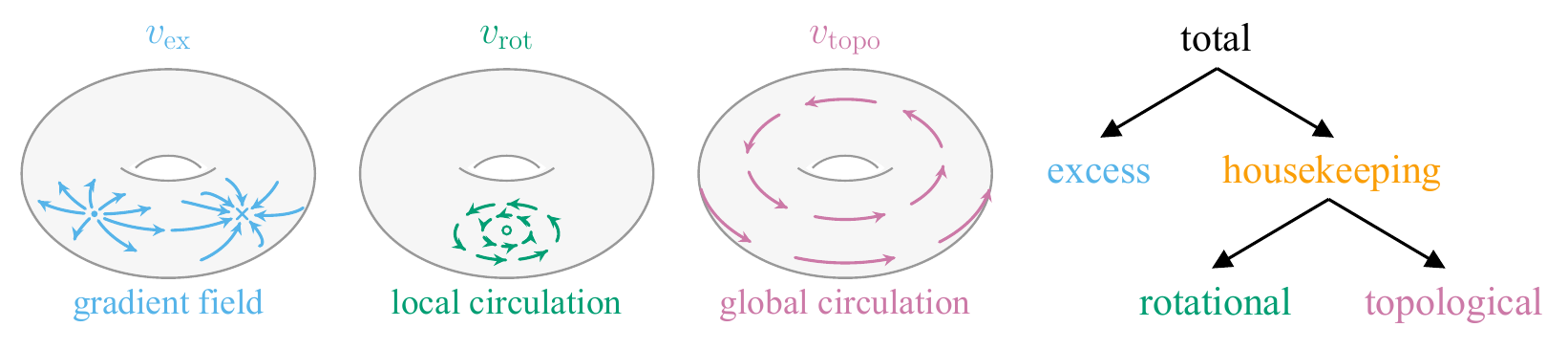}
    \caption{Schematic illustration of the excess--rotational--topological decomposition of the entropy production.
    We first orthogonally decompose the mean local velocity $v$ into the excess part $v_{\mathrm{ex}}$ and the housekeeping part $v_{\mathrm{hk}}$.
    Then, we further decompose the housekeeping part $v_{\mathrm{hk}}$ into the rotational part $v_{\mathrm{rot}}$ and the topological part $v_{\mathrm{topo}}$.
    We decompose the mean local velocity $v$ into three orthogonal components: the excess component $v_{\mathrm{ex}}$, the rotational component $v_{\mathrm{rot}}$, and the topological component $v_{\mathrm{topo}}$.
    As a result, the entropy production rate $\sigma$ is decomposed into three corresponding nonnegative contributions.}
    \label{fig:Topological_Decomposition}
\end{figure*}
\begin{figure}
    \centering
    \includegraphics[width=\linewidth]{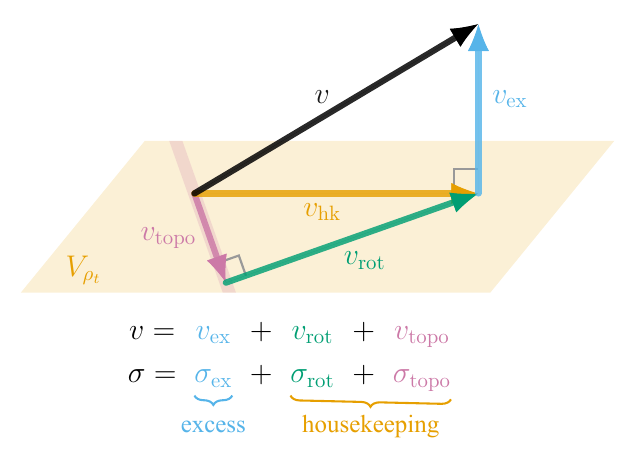}
    \caption{Schematic illustration of the orthogonality of the excess--rotational--topological decomposition.
    In addition to the housekeeping--excess decomposition shown in Fig.~\ref{fig:Schematic_Vector_Decomposition_Optimization}, the housekeeping velocity $v_{\mathrm{hk}}$ is further decomposed into rotational and topological parts, $v_{\mathrm{rot}}$ and $v_{\mathrm{topo}}$, which are orthogonal to each other.}
    \label{fig:Schematic_Vector_Decomposition}
\end{figure}
We first consider closed manifolds, i.e., compact manifolds without boundary.
Before giving the precise formulation, we explain the origin of the topological contribution to the EPR with a simple example.
On a flat two-dimensional torus with constant $D^{\mu\nu}$ and an instantaneously uniform density,
let $v$ be a nonzero constant velocity along one of the periodic directions.
This velocity carries a current winding around a noncontractible cycle (see Fig.~\ref{fig:Topological_Decomposition}).
Being divergence free, it leaves the density unchanged and therefore belongs entirely to the housekeeping part.
It nevertheless cannot be written in the rotational form of Eq.~\eqref{eq:Helmholtz_decomposition_v} because the derivatives of a globally defined vector potential have vanishing spatial average on the torus, whereas a constant velocity does not.
Noncontractible cycles thus allow a housekeeping contribution beyond the rotational part.
Such an additional contribution is absent in topologically trivial spaces.

The mathematical basis of the excess--rotational--topological decomposition is the weighted Hodge decomposition theorem~\cite{Warner_book_1983, Bueler1999-zc},
which underlies Witten's proof of the index theorem in supersymmetric quantum mechanics~\cite{Witten1982-cy}.
At each fixed time, the theorem gives the orthogonal decomposition of the velocity field as
\begin{align}
    v^{\mu} &= \underbrace{\underbrace{D^{\mu \nu} (\dd_0 \alpha)_{\nu}}_{v_{\mathrm{ex}}^{\mu}}}_{\text{excess}} + \underbrace{\underbrace{D^{\mu \nu} (\delta_1 \beta)_{\nu}}_{v_{\mathrm{rot}}^{\mu}} + \underbrace{\gamma^{\mu}}_{v_{\mathrm{topo}}^{\mu}}}_{\text{housekeeping}},
    \label{eq:closed_topological_decomposition_v}
\end{align}
where $\alpha$ is a scalar potential, $\beta^{\mu \nu} = - \beta^{\nu \mu}$ is an antisymmetric tensor field, and $\gamma^{\mu}$ is the weighted harmonic component satisfying
\begin{equation}
    \nabla_{\mu} (\gamma^{\mu} \rho_t) = 0,\quad \text{and} \quad \partial_{\mu} \gamma_{\nu} - \partial_{\nu} \gamma_{\mu} = 0
    \label{eq:weighted_harmonic_conditions}
\end{equation}
with $\gamma_{\mu} \coloneq (D^{-1})_{\mu \nu} \gamma^{\nu}$.
The weighted codifferential $\delta_1$ is the adjoint, with respect to the inner product~\eqref{eq:inner_product}, of the exterior derivative $\dd_1$.
The explicit form of $\delta_1$ reads $(\delta_1 \beta)_{\nu} = - \frac{1}{\rho_t} \nabla_{\mu} (D^{\mu \lambda} \beta_{\lambda \nu} \rho_t)$,
and then we have $D^{\mu \nu} (\delta_1 \beta)_{\nu} = \frac{1}{\rho_t} \nabla_{\nu} (\beta^{\mu \nu} \rho_t)$.
The theorem ensures that these three components are uniquely determined and mutually orthogonal with respect to Eq.~\eqref{eq:inner_product},
even though the potentials need not be unique.
Their mutual orthogonality gives
\begin{equation}
    \sigma = \sigma_{\mathrm{ex}} + \sigma_{\mathrm{rot}} + \sigma_{\mathrm{topo}}, \label{eq:closed_topological_EPR_decomposition}
\end{equation}
where $\sigma_{\mathrm{rot}}\coloneq\|v_{\mathrm{rot}}\|_{\rho_t}^2$ and $\sigma_{\mathrm{topo}}\coloneq\|v_{\mathrm{topo}}\|_{\rho_t}^2$ are nonnegative.
The first term in Eq.~\eqref{eq:closed_topological_decomposition_v} gives the excess part.
The antisymmetry of $\beta^{\mu \nu}$ ensures that $\nabla_{\mu} (v_{\mathrm{rot}}^{\mu} \rho_t) = 0$.
Thus, both $v_{\mathrm{rot}}$ and $v_{\mathrm{topo}}$ preserve the probability density,
and therefore count as housekeeping velocities.

Several earlier studies have investigated the related decomposition of the EPR in more specialized settings.
Reference~\cite{Nakazato2021-lj} related the excess contribution to optimal transport and expressed the remaining current using a curl of a vector potential in three-dimensional (topologically trivial) Euclidean space.
It also briefly noted the possible use of the non-Euclidean Helmholtz--Hodge decomposition (Hodge decomposition) in more general settings, but did not pursue it further.
In this work, we have explicitly identified the topological part in the EPR, by pointing out that the weighted, instead of ordinary, Hodge decomposition is necessary.
References~\cite{Qian1999-se,O-Byrne2024-cf} identified topological contributions of stationary circulating currents on closed Riemannian manifolds using the unweighted Hodge decomposition.
Our excess--rotational--topological decomposition does not reduce to theirs even in the steady state,
because we use the instantaneous density, which is generally nonuniform, as the weight.
Since this weight is that of the inner product~\eqref{eq:inner_product}, the three mean local velocities are mutually orthogonal,
and the EPR splits into three nonnegative contributions.
Moreover, the decomposition applies to nonstationary states as well as to the steady state.
In contrast, the decomposition in Refs.~\cite{Qian1999-se,O-Byrne2024-cf} was formulated for steady states and is not orthogonal with respect to Eq.~\eqref{eq:inner_product}, so that the individual contributions to the EPR can be negative.
In addition, our decomposition extends to noncompact manifolds and manifolds with boundary, as shown in Sec.~\ref{sec:Topological_decomposition_EPR_general_case}.

To understand the distinction between the three components,
we examine the circulation of the velocity around a closed loop $C$, $\oint_C w_\mu \, \dd x^\mu$, with $w_{\mu} = (D^{-1})_{\mu\nu} w^\nu$, as suggested by the torus example above.
The excess velocity has no circulation because it can be written as a gradient of a scalar function, $(v_{\mathrm{ex}})_{\mu} = \partial_\mu \alpha$.
On the other hand, the rotational velocity and the topological velocity can have nonzero circulation around a noncontractible cycle.
To distinguish them, let us consider the circulation around an infinitesimal rectangular loop with sides $\varepsilon$ and $\eta$ along the $\nu$ and $\lambda$ directions, which is given by
\begin{equation}
    \oint w_\mu \, \dd x^\mu = \varepsilon \eta (\partial_{\nu} w_\lambda - \partial_\lambda w_\nu) + o(\varepsilon \eta).
\end{equation}
Thus, the antisymmetric derivative $\partial_{\nu} w_\lambda - \partial_\lambda w_\nu$ measures the local circulation of the velocity.
In particular, the topological part does not have such local circulation because of Eq.~\eqref{eq:weighted_harmonic_conditions}.
Therefore, a nonzero rotational part necessarily involves local circulation, whereas a nonzero topological part has global circulation without local circulation.
Since any contractible cycle can be constructed as a sum of infinitesimal loops,
such global circulation must occur along a noncontractible cycle, justifying the identification of the third term in Eq.~\eqref{eq:closed_topological_decomposition_v} as the topological contribution.

The topological interpretation also follows from the identification of weighted harmonic one-forms with the first de Rham cohomology group $\mathcal{H}_{\mathrm{dR}}^1=\operatorname{Ker}\dd_1/\operatorname{Im}\dd_0$~\cite{Warner_book_1983}.
Here, $\dd_0$ and $\dd_1$ denote the exterior derivatives acting on scalar functions and 1-forms, respectively.
They are defined by $(\dd_0\phi)_\mu = \partial_\mu \phi$ and $(\dd_1 w)_{\mu\nu} = (\partial_\mu w_\nu - \partial_\nu w_\mu)/2$.
The quotient distinguishes one-forms without local circulation that cannot be written as gradients of globally single-valued potentials.
On a closed manifold, each class has a unique weighted harmonic representative, so the dimension of the harmonic space equals the first Betti number, i.e., the number of independent one-dimensional cycles.
In particular, $\sigma_{\mathrm{topo}}$ vanishes whenever $\mathcal{H}_{\mathrm{dR}}^1=0$, while a two-dimensional torus supports two independent harmonic components associated with its two fundamental cycles.
Although the number of independent harmonic components is determined solely by the topology of the manifold, their representatives depend on $\rho_t$ and $D^{-1}$, while the value of $\sigma_{\mathrm{topo}}$ also depends on the projection of the actual velocity onto this space.

\subsection{Example: Excess--rotational--topological decomposition on a torus}\label{sec:Example_Torus}
\begin{figure*}[t]
    \centering
    \includegraphics[width = \linewidth]{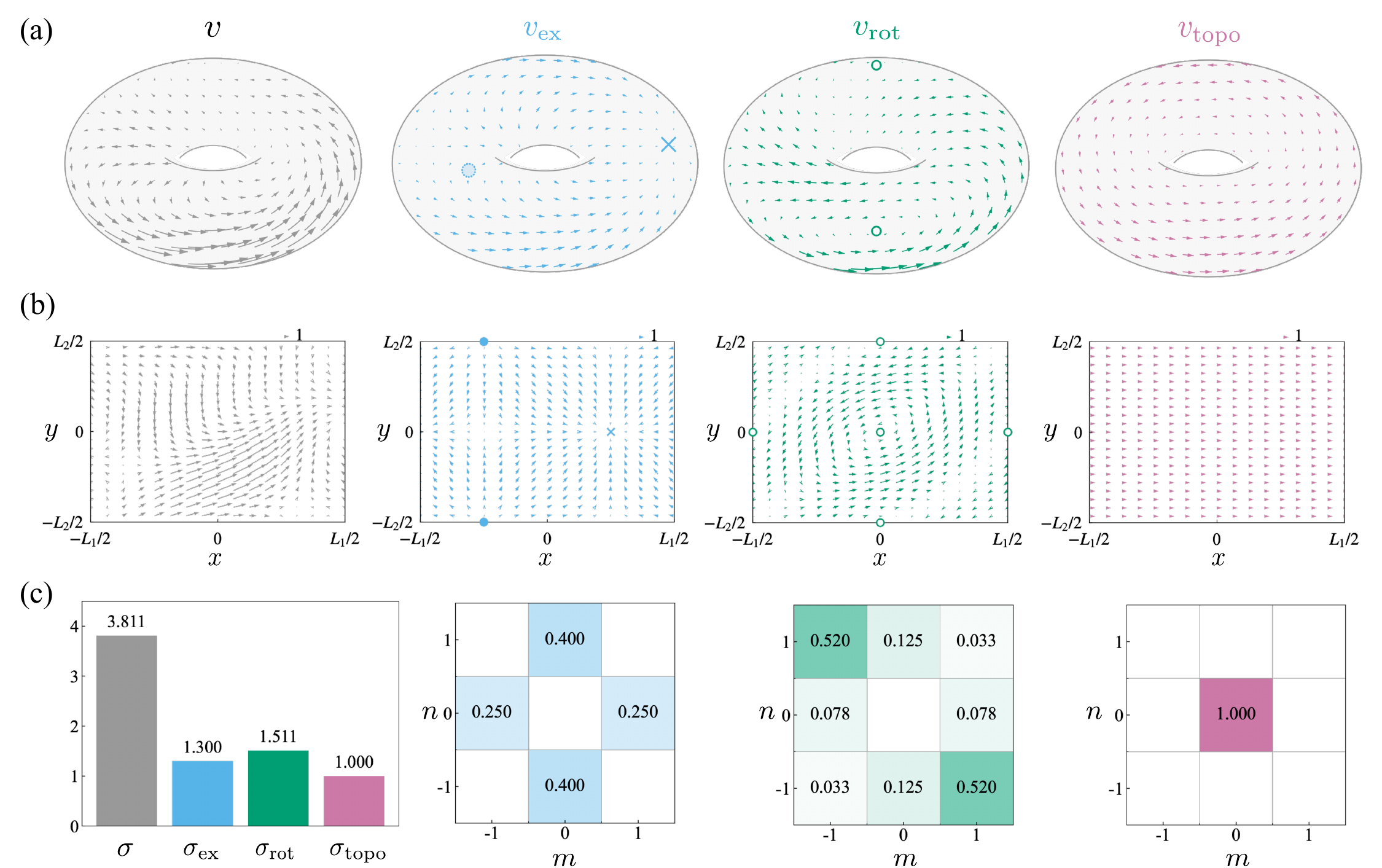}
    \caption{
    Excess--rotational--topological decomposition of the EPR on a two-dimensional flat torus.
    (a), (b) The decomposition of the mean local velocity on a torus (panel (a)) and on the corresponding two-dimensional flat space with periodic boundary conditions (panel (b)).
    For visualization, the flat torus is drawn as a torus embedded in three-dimensional space (panel (a)).
    The mean local velocity $v$ (gray arrows) is decomposed into the excess part $v_{\mathrm{ex}}$ (blue arrows), the rotational part $v_{\mathrm{rot}}$ (green arrows), and the topological part $v_{\mathrm{topo}}$ (purple arrows).
    A blue dot and a blue cross mark the source and sink of the excess part, respectively.
    A blue dot in panel (a) is behind the torus, and a blue cross in panel (a) is in front of the torus.
    Green dots mark the centers of circulation of the rotational part.
    (c) The decomposition of the EPR.
    The heatmaps show the contribution of each Fourier mode to the excess EPR $\sigma_{\mathrm{ex}}$ (blue), the rotational EPR $\sigma_{\mathrm{rot}}$ (green), and the topological EPR $\sigma_{\mathrm{topo}}$ (purple).
    In this example, the potentials are $\phi = \sin(2 \pi x^1/L_1) + \cos (2 \pi x^2/L_2)$ and $\psi = 0.5 (\cos (2 \pi x^1/L_1) + \cos (2 \pi x^2/L_2)) + 0.2 \cos (2 \pi x^1/L_1 + 2 \pi x^2/L_2) + 0.8 \cos (2 \pi x^1/L_1 - 2 \pi x^2/L_2)$.
    Thus, Fourier modes with $\abs{m} > 1$ or $\abs{n} > 1$ vanish, and the heatmaps are nonzero only for $m, n \in \{0, \pm 1\}$.
    The topological velocity is given by $v_{\mathrm{topo}} = (1.0, 0.0)^{\top}$.
    The parameters of the numerical example are $L_1 = 2\pi, L_2 = \sqrt{2}\pi, D_1 = 1.0, D_2 = 0.8$.
    }
    \label{fig:example_torus}
\end{figure*}
As an example, we demonstrate the excess--rotational--topological decomposition of the mean local velocity on a two-dimensional flat torus,
which is a closed manifold.
The torus is made by identifying opposite edges of a rectangle with side lengths $L_1$ and $L_2$.
We denote the corresponding coordinates of the rectangle by $(x^1, x^2)$.
This manifold describes, for example, a two-dimensional system with periodic boundary conditions, or a pair of coupled rotary motors such as F$_\mathrm{o}$F$_1$-ATP synthase~\cite{Lathouwers2020-qp}.

We take the diffusion tensor to be constant and diagonal, $D = \operatorname{diag}(D_1, D_2)$, so that $(D^{-1})_{11} = D_1^{-1}, (D^{-1})_{22} = D_2^{-1}$, and $(D^{-1})_{12} = 0$.
The volume element is then $\mathrm{dvol}_{D^{-1}} = (D_1 D_2)^{-1/2} \, \dd x^1\, \dd x^2$.
We decompose a given mean local velocity $v$ into its excess, rotational, and topological components, taking the probability density to be instantaneously uniform, $\rho_t = \sqrt{D_1 D_2}/(L_1 L_2)$.
This instantaneous uniformity does not imply $\partial_t \rho_t = 0$.
For a uniform density, the mean local velocity reduces to the drift, $v^{\mu} = K^{\mu\nu}F_{\nu}$, which may contain both excess and housekeeping contributions.
Because the density and diffusion tensor are spatially uniform, different Fourier modes are orthogonal in the inner product~\eqref{eq:inner_product}.
We therefore expand $v^{\mu}$ in a Fourier series:
\begin{align}
    \hat{v}_{m,n}^{\mu} &\coloneq \frac{1}{L_1 L_2} \int_M v^{\mu} e^{- \mathrm{i} (\xi_m x^1 + \eta_n x^2)}\, \dd x^1\, \dd x^2,\\
    v^{\mu} &= \sum_{m,n \in \mathbb{Z}} \hat{v}_{m,n}^{\mu} e^{\mathrm{i} (\xi_m x^1 + \eta_n x^2)},
\end{align}
where $\xi_m \coloneq 2\pi m/L_1,\ \eta_n \coloneq 2\pi n/L_2\ (m, n \in \mathbb{Z})$ are the wave numbers.

For constant $D$ and uniform $\rho_t$, constant velocity fields along the two periodic directions are harmonic, and since the dimension of the harmonic subspace equals the first Betti number $b_1 = 2$, they span it.
Orthogonal projection of $v$ onto this subspace therefore gives its spatial average, or, equivalently, its zero Fourier mode:
\begin{equation}
    v_{\mathrm{topo}}^\mu=\hat v_{0,0}^\mu= \frac{1}{L_1 L_2} \int_M v^\mu \, \dd x^1\, \dd x^2.
\end{equation}

In this example, $D^{1 \nu}(\delta_1 \beta)_{\nu} = \partial_2 \beta^{12}, D^{2 \nu}(\delta_1 \beta)_{\nu} = -\partial_1 \beta^{12}$,
so the Hodge decomposition of $v$~\eqref{eq:closed_topological_decomposition_v} reads
\begin{equation}
    \begin{pmatrix}
        v^1\\
        v^2
    \end{pmatrix}
    =
    \begin{pmatrix}
        D_1 \partial_1 \phi + \partial_2 \psi + (v_{\mathrm{topo}})^1\\
        D_2 \partial_2 \phi - \partial_1 \psi + (v_{\mathrm{topo}})^2
    \end{pmatrix},
    \label{eq:torus_v}
\end{equation}
where $\phi \coloneq \alpha$ and $\psi \coloneq \beta^{12}$ are scalar functions on $M$.
For each nonzero Fourier mode $(m,n)\neq(0,0)$, Fourier transforming Eq.~\eqref{eq:torus_v} and eliminating the potentials yields the excess and rotational components:
\begin{align}
    \begin{pmatrix}
        (\hat{v}_\mathrm{ex})_{m,n}^1\\
        (\hat{v}_\mathrm{ex})_{m,n}^2
    \end{pmatrix}
    &= \frac{\xi_m \hat{v}_{m,n}^1 + \eta_n \hat{v}_{m,n}^2}{D_1\xi_m^2+D_2\eta_n^2}
    \begin{pmatrix}
        D_1 \xi_m\\
        D_2 \eta_n
    \end{pmatrix},\\
    \begin{pmatrix}
        (\hat{v}_\mathrm{rot})_{m,n}^1\\
        (\hat{v}_\mathrm{rot})_{m,n}^2
    \end{pmatrix}
    &= \frac{D_2 \eta_n \hat{v}_{m, n}^1 - D_1 \xi_m \hat{v}_{m, n}^2}{D_1\xi_m^2+D_2\eta_n^2}
    \begin{pmatrix}
        \eta_n\\
        - \xi_m
    \end{pmatrix}.
\end{align}
For each nonzero mode, the excess component is parallel to $(D_1\xi_m,D_2\eta_n)$, whereas the rotational component is parallel to $(\eta_n,-\xi_m)$.
These directions are orthogonal with respect to the $D^{-1}$ metric.
Both components therefore have no zero mode.

Since the factors of $\sqrt{D_1 D_2}$ in $\rho_t$ and $\mathrm{dvol}_{D^{-1}}$ cancel, $\sigma = (L_1 L_2)^{-1} \int_M \left[ (v^1)^2/D_1 + (v^2)^2/D_2 \right] \, \dd x^1\, \dd x^2$.
Parseval's theorem gives
\begin{align}
    \sigma = \sum_{m,n \in \mathbb{Z}} \left[\frac{\abs{\hat{v}_{m,n}^1}^2}{D_1} + \frac{\abs{\hat{v}_{m,n}^2}^2}{D_2}\right].
\end{align}
Thus, the topological EPR is determined entirely by the zero Fourier mode, which corresponds to the spatially averaged velocity:
\begin{equation}
    \sigma_{\mathrm{topo}} = \frac{\abs{\hat{v}_{0,0}^1}^2}{D_1} + \frac{\abs{\hat{v}_{0,0}^2}^2}{D_2}.
\end{equation}
The excess and rotational EPRs arise from nonzero Fourier modes:
\begin{align}
    \sigma_{\mathrm{ex}} &= \sum_{(m,n) \neq (0,0)} \frac{\abs{\xi_m \hat{v}_{m,n}^1 + \eta_n \hat{v}_{m,n}^2}^2}{D_1\xi_m^2+D_2\eta_n^2},\\
    \sigma_{\mathrm{rot}} &= \sum_{(m,n) \neq (0,0)} \frac{\abs{D_2 \eta_n \hat{v}_{m, n}^1 - D_1 \xi_m \hat{v}_{m, n}^2}^2}{D_1 D_2 (D_1\xi_m^2+D_2\eta_n^2)}.
\end{align}
Figure~\ref{fig:example_torus} shows the resulting decomposition for a specific choice of $\phi$ and $\psi$, together with the contribution of each Fourier mode to the three components of the EPR.

\section{Excess--rotational--topological decomposition of the EPR: general case}\label{sec:Topological_decomposition_EPR_general_case}
\begin{figure*}[t]
    \centering
    \includegraphics[width =\linewidth]{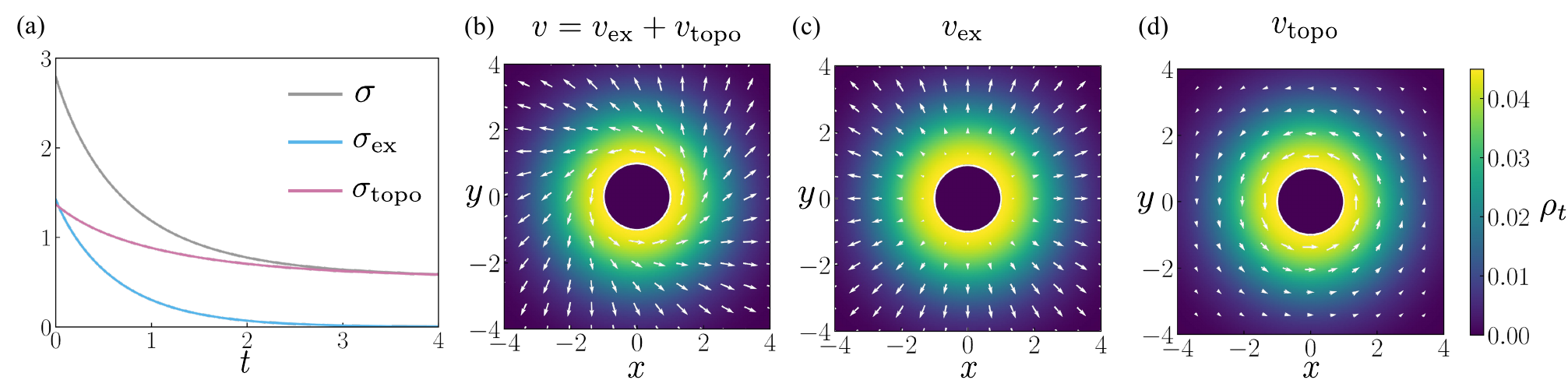}
    \caption{
    Numerical demonstration of the excess--rotational--topological decomposition of the EPR.
    (a) Time evolution of $\sigma, \sigma_{\mathrm{ex}}$, and $\sigma_{\mathrm{topo}}$.
    (b)--(d) Snapshots of the probability density $\rho_t$ and vector fields of (b) $v$, (c) $v_{\mathrm{ex}}$, and (d) $v_{\mathrm{topo}}$ at $t = 0.5$.
    The vector fields are scaled by a factor of $1/3$ for visibility.
    The parameters are set to $a = 1, k_{\mathrm{B}}T = 1, K = D/(k_{\mathrm{B}} T) = 1, R_0 = 4, \kappa = 2, Q = 4\pi, s_0 = 1$, and hence $D = 1$.}
    \label{fig:example_hole}
\end{figure*}
On noncompact manifolds or manifolds with boundary, the correspondence between topology and the harmonic part of the Hodge decomposition used above does not hold in general~\cite{Bueler1999-zc, Schwarz_book_1995, Carron2007-zc}.
On manifolds with boundary, the Hodge decomposition still holds~\cite{Schwarz_book_1995}, but the correspondence between its harmonic part and cohomology depends on the boundary conditions.
We instead extract the topological contribution directly by projecting the housekeeping velocity onto the space of velocity fields associated with one-forms without local circulation.
We note that the construction in this section equally applies to the closed manifolds discussed in Sec.~\ref{sec:Topological_decomposition_of_EPR_closed_manifolds}.

We first observe that the quotient structure in $\mathcal{H}_{\mathrm{dR}}^1$ is already respected by the definition of the housekeeping velocity~\eqref{eq:housekeeping_velocity}.
As shown in Appendix~\ref{sec:orthogonal_complement_of_V_rho_t}, the housekeeping velocity is orthogonal to all vector fields associated with the gradient $\dd_0 \phi$.
Therefore, the pairing of any one-form $\gamma$ with the housekeeping velocity, given by $\int_M \gamma_{\mu} v_{\mathrm{hk}}^{\mu} \rho_t\, \mathrm{dvol}_{D^{-1}} = \langle D\gamma, v_{\mathrm{hk}} \rangle_{\rho_t}$, satisfies
\begin{equation}
    \left\langle D(\gamma+\dd_0\phi), v_{\mathrm{hk}}\right\rangle_{\rho_t}=\left\langle D\gamma, v_{\mathrm{hk}} \right\rangle_{\rho_t}
    \label{eq:cohomology_pairing}
\end{equation}
for any scalar function $\phi$.
Here, we consider $\gamma$ and $\phi$ such that both sides of Eq.~\eqref{eq:cohomology_pairing} are finite.
Thus, the pairing is unchanged by adding a gradient to $\gamma$ and, in particular for $\gamma \in \operatorname{Ker} \dd_1$, depends only on the cohomology class $[\gamma] \in \mathcal{H}_{\mathrm{dR}}^1$.
This leads us to define the topological part $v_{\mathrm{topo}}$ of $v_{\mathrm{hk}}$ as its orthogonal projection onto $D \operatorname{Ker} \dd_1$.
The topological EPR is then given by the variational formula
\begin{equation}
    \sigma_{\mathrm{topo}} \coloneq \sup_{\substack{\gamma \in \operatorname{Ker}\dd_1,\ \|D \gamma\|_{\rho_t} \leq 1}} \langle D \gamma,v_{\mathrm{hk}} \rangle_{\rho_t}^2.
    \label{eq:topological_EPR}
\end{equation}
Since the pairing vanishes for $\gamma\in\operatorname{Im}\dd_0$, only nontrivial cohomology classes can contribute to $\sigma_{\mathrm{topo}}$, justifying its name.
The residual part $v_{\mathrm{hk}} - v_{\mathrm{topo}} = v_{\mathrm{rot}}$ is orthogonal to $v_{\mathrm{topo}}$ by definition, and we obtain the decomposition of the EPR as $\sigma = \sigma_{\mathrm{ex}} + \sigma_{\mathrm{rot}} + \sigma_{\mathrm{topo}}$,
which reduces to Eq.~\eqref{eq:closed_topological_EPR_decomposition} if the manifold is closed.

The dual problem of the maximization in Eq.~\eqref{eq:topological_EPR} gives another variational expression for the topological EPR (see Appendix~\ref{sec:Details_general_case_topological_decomposition_EPR} for the proof):
\begin{equation}
    \sigma_{\mathrm{topo}} = \inf_{\substack{u \in V_{\rho_t},\\ \langle D \eta, u \rangle_{\rho_t} = 0,\ \forall [\eta] \in \mathcal{H}_{\mathrm{dR}}^1}} \|v_{\mathrm{hk}} - u\|^2_{\rho_t}.
    \label{eq:topological_EPR_dual}
\end{equation}
Here, the pairing must vanish for every cohomology class, including those that admit no representative $\eta$ with finite norm $\|D \eta\|_{\rho_t} < \infty$.
The expression~\eqref{eq:topological_EPR_dual} shows that $\sigma_{\mathrm{topo}}$ quantifies the part of the housekeeping dissipation that cannot be accounted for by flows with trivial pairings with cohomology, $\langle D \eta, u \rangle_{\rho_t} = 0$ (see Sec.~\ref{sec:Cycle_decomposition}).
In particular, if $\sigma_{\mathrm{topo}} = 0$, there exists a sequence of housekeeping vector fields $u_n \in V_{\rho_t}$ such that
\begin{equation}
    \langle D \eta, u_n \rangle_{\rho_t} = 0\ (\forall [\eta] \in \mathcal{H}_{\mathrm{dR}}^1) \quad \text{and} \quad u_n \xrightarrow{\text{a.e.}} v_{\mathrm{hk}}.
\end{equation}
Appendix~\ref{sec:Details_general_case_topological_decomposition_EPR} provides an example in which $v_{\mathrm{hk}}$ itself has a nontrivial pairing with cohomology despite $\sigma_{\mathrm{topo}} = 0$, while a sequence of vector fields $u_n$ with trivial pairings converges to $v_{\mathrm{hk}}$ at every point.
By Eq.~\eqref{eq:topological_EPR}, such a nontrivial pairing can occur only for a cohomology class that admits no representative of finite norm.
The example thus demonstrates that pairings with such classes need not be continuous with respect to the EPR norm, even under almost-everywhere convergence of the velocity fields.

In contrast, the pairing entering Eq.~\eqref{eq:topological_EPR} involves only cohomology classes that admit representatives of finite norm.
The relevant version of de Rham cohomology, called the reduced $L^2$-cohomology~\cite{Bueler1999-zc}, is given by
\begin{equation}
    \overline{\mathcal{H}}_{\mathrm{dR}}^1 \coloneq \operatorname{Ker}\dd_1 / \overline{\operatorname{Im}\dd_0},
\end{equation}
where the space of gradient fields in the quotient is replaced by its closure.
Equation~\eqref{eq:topological_EPR} implies that $\sigma_{\mathrm{topo}} > 0$ if and only if $v_{\mathrm{hk}}$ has a nontrivial pairing with some class in $\overline{\mathcal{H}}_{\mathrm{dR}}^1$.
For velocity fields $u$ of finite norm, the Cauchy--Schwarz inequality gives
\begin{equation}
    \abs{\langle D \gamma, u \rangle_{\rho_t}}^2 \leq \|D \gamma\|_{\rho_t}^2 \|u\|_{\rho_t}^2.
\end{equation}
This ensures that the pairings with the reduced cohomology are continuous with respect to the EPR norm of the velocity field,
in contrast to the discontinuous pairing discussed above.
Our theory thus reveals that it is the reduced cohomology, rather than the ordinary cohomology, that characterizes the topological contribution to the EPR.

\subsection{Example: Two-dimensional flat space with a hole}\label{subsec:Example_2}
As an example of the excess--rotational--topological decomposition on noncompact manifolds with boundary,
we consider the relaxation process on a two-dimensional flat space with a hole of radius $a$.
The manifold is $M = \{(r, \theta) \in \mathbb{R}_{\geq a} \times [0, 2\pi)\}$ in polar coordinates, with $x^1 = r$ and $x^2 = \theta$.
The manifold is noncompact and has a boundary at $r = a$.
The system is in contact with a single heat bath at temperature $T$
and satisfies the fluctuation--dissipation relation $K^{\mu \nu} = (k_{\mathrm{B}}T)^{-1} D^{\mu \nu}$,
where $D^{\mu \nu}$ and $K^{\mu \nu}$ are isotropic, with components
\begin{equation}
    D^{11} = D, \quad D^{22} = \frac{D}{r^2}, \quad D^{12} = D^{21} = 0.
\end{equation}
The metric and the volume element are then
\begin{align}
    \begin{split}
        &(D^{-1})_{11} = D^{-1},\quad (D^{-1})_{22} = \frac{r^2}{D},\\
        &(D^{-1})_{12} = (D^{-1})_{21} = 0,\\
        &\mathrm{dvol}_{D^{-1}} = D^{-1} r\, \dd r\, \dd \theta.
    \end{split}
\end{align}
Thus $D\,(D^{-1})_{\mu\nu}$ coincides with the Euclidean metric in polar coordinates, $\operatorname{diag}(1, r^2)$.
The system is confined in the potential
\begin{equation}
    U(r) = \frac{\kappa}{2} (r - R_0)^2 \mathbbm{1}_{\{r \geq R_0\}}(r),
\end{equation}
where $\mathbbm{1}_{A}$ is the indicator function of the set $A$,
and is driven by the nonconservative force
\begin{equation}
    f_{1}^{\mathrm{nc}}(r) = 0,\quad f_{2}^{\mathrm{nc}}(r) = \frac{Q}{2 \pi}.
\end{equation}
Starting from
\begin{equation}
    \rho_0(r) = \frac{D \exp [- (r - a)^2/(2 s_0^2)] \mathbbm{1}_{\{r \geq a\}} (r)}{2 \pi (s_0^2 + a s_0 \sqrt{\pi / 2})},
\end{equation}
the system relaxes to the nonequilibrium steady state
\begin{equation}
    \rho_{\mathrm{ss}}(r) = \frac{\exp(-U(r)/(k_{\mathrm{B}}T)) \mathbbm{1}_{\{r \geq a\}}(r)}{\int_{M} \exp(-U(r)/(k_{\mathrm{B}}T))\, \mathrm{dvol}_{D^{-1}}}.
\end{equation}
Although $\rho_{\mathrm{ss}}(r)$ is the same as the equilibrium distribution with respect to the potential $U(r)$,
the system is in the nonequilibrium steady state because of the nonconservative force.
Such a system could be experimentally realized with optical traps~\cite{Roichman2008-bx}.

Since the first de Rham cohomology group of $M$ is given by $\mathcal{H}_{\mathrm{dR}}^1 = \mathbb{R} [\dd \theta]$ (see Appendix~\ref{sec:First_de_Rham_cohomology_plane_with_a_hole} for details),
the mean local velocity is decomposed into the excess and topological parts as
\begin{equation}
    \underbrace{v^{1} = - \partial_1 (K U + D \ln \rho_t)}_{\text{excess}},\quad \underbrace{v^{2} = \frac{K Q}{2 \pi r^2}}_{\text{topological}},
\end{equation}
where $K = D/(k_{\mathrm{B}} T)$.
The angular component $v^{2}$ is the topological mean local velocity, which circulates around the hole.
In this example, the housekeeping part is purely topological ($\sigma_{\mathrm{rot}} = 0$).

Figure~\ref{fig:example_hole}(a) shows the numerically obtained time evolution of the EPR and its components.
While the excess EPR decays to zero, the topological EPR remains nonzero in the steady state.

\section{Cycle decomposition}\label{sec:Cycle_decomposition}
\begin{figure}[t]
    \centering
    \includegraphics[width=0.3\textwidth]{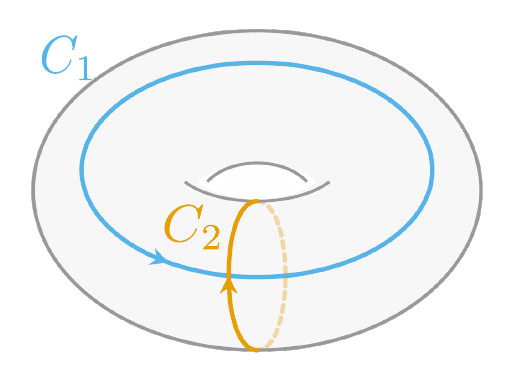}
    \caption{
        Schematic of two independent cycles $C_1$ and $C_2$ on a torus.
    }
    \label{fig:Schematic_Torus_Cycles}
\end{figure}

In this section, we decompose the topological EPR into contributions from homologically independent cycles, expressing it in terms of cycle currents and cycle affinities in analogy with discrete systems~\cite{Schnakenberg1976-qu,Andrieux2007-mu, Yoshimura2023-zh, Dal_Cengio2023-hu}.
To do so, we choose a basis $\{[\eta^j]\}_{j=1}^{\dim \mathcal{H}_{\mathrm{dR}}^1}$ of $\mathcal{H}_{\mathrm{dR}}^1$ that is dual to a set of independent cycles $\{C_k\}_{k=1}^{\dim \mathcal{H}_{\mathrm{dR}}^1}$, that is, $\oint_{C_k} \eta^j_{\mu}\, \dd x^{\mu} = \delta^{j}_k$ (see Fig.~\ref{fig:Schematic_Torus_Cycles} for a schematic of the cycles).
This normalization is independent of the choice of representative $\eta^j$ in the cohomology class $[\eta^j]$.
Such a construction is possible because each cohomology class $[\eta^j]$ is uniquely determined by the linear functional $C \mapsto \oint_{C} \eta^j_{\mu}\, \dd x^{\mu}$ on cycles.
We choose this basis so that its first $\dim \overline{\mathcal{H}}_{\mathrm{dR}}^1$ elements form a basis of the reduced cohomology $\overline{\mathcal{H}}_{\mathrm{dR}}^1 \subseteq \mathcal{H}_{\mathrm{dR}}^1$.

We first introduce the cycle current $\mathcal{J}^j$ associated with the $j$-th cycle $C_j$ as the pairing of the housekeeping velocity with the dual one-form $\eta^j$:
\begin{equation}
    \mathcal{J}^j \coloneq \int_M \eta^j_{\mu} v_{\mathrm{hk}}^{\mu} \rho_t\, \mathrm{dvol}_{D^{-1}} = \langle D \eta^j, v_{\mathrm{hk}}\rangle_{\rho_t}.
    \label{eq:cycle_current}
\end{equation}
We choose the representative $\eta^j$ such that the integral in Eq.~\eqref{eq:cycle_current} is finite.
By Eq.~\eqref{eq:cohomology_pairing}, $\mathcal{J}^j$ then depends only on the cohomology class $[\eta^j]$.
We note that the argument in the optimization problem in Eq.~\eqref{eq:topological_EPR_dual} consists of the housekeeping velocities with vanishing cycle currents, $\mathcal{J}^j = 0$ for all $j$.
We then expand $[D^{-1} v_{\mathrm{topo}}] \in \overline{\mathcal{H}}_{\mathrm{dR}}^1$ as
\begin{equation}
    [D^{-1} v_{\mathrm{topo}}] = \sum_{j=1}^{\dim \overline{\mathcal{H}}_{\mathrm{dR}}^1} \mathcal{A}_j [\eta^j],
\end{equation}
where the coefficient $\mathcal{A}_j$ is called the cycle affinity and is given by
\begin{equation}
    \mathcal{A}_j = \oint_{C_j} (D^{-1})_{\mu \nu} v_{\mathrm{topo}}^{\nu}\, \dd x^{\mu}.
\end{equation}
Because the pairing~\eqref{eq:cohomology_pairing} depends only on the (reduced) cohomology class, the topological EPR can be written as
\begin{equation}
    \sigma_{\mathrm{topo}} = \langle v_{\mathrm{topo}}, v_{\mathrm{hk}} \rangle_{\rho_t} = \sum_{j=1}^{\dim \overline{\mathcal{H}}_{\mathrm{dR}}^1} \mathcal{A}_j \mathcal{J}^j.
    \label{eq:cycle_decomposition}
\end{equation}
Although the individual contributions $\mathcal{A}_j \mathcal{J}^j$ can be negative and depend on the choice of cycles, their sum is nonnegative and independent of this choice.

A cycle decomposition for Langevin systems was obtained in Refs.~\cite{Qian1999-se, O-Byrne2024-cf} for the steady state on closed manifolds.
Our formulation does not reduce to theirs in the steady state because our topological EPR does not reduce to the corresponding EPR in Refs.~\cite{Qian1999-se, O-Byrne2024-cf} as discussed in Sec.~\ref{subsec:excess_rotational_topological_decomposition_for_closed_manifolds}.

\section{Projective TUR}\label{sec:Projective_TUR}
In this section, we show that the excess--rotational--topological decomposition refines the thermodynamic uncertainty relation (TUR)~\cite{Barato2015-ub, Gingrich2016-zd, Horowitz2020-jz}.
The TUR provides a lower bound on the entropy production in terms of the relative fluctuations of current observables.
We consider the current observable from time $t_0$ to $t$ associated with a covariant vector field $\zeta_\mu$,
\begin{equation}
    J_{\zeta}[t_0, t] \coloneq \int_{t_0}^{t} \zeta_{\mu}(x(s), s) \circ \dd x^{\mu}(s),
\end{equation}
where $\circ$ denotes the Stratonovich product.
When $M$ has a boundary, $\zeta_\mu$ must satisfy $D^{\mu \nu} \zeta_{\mu} n_{\nu}=0$ on $\partial M$.
For overdamped Langevin systems, the short-time TUR reads~\cite{Otsubo2020-fb, Miller2025-hl}
\begin{equation}
    \frac{(j_{\zeta})^2}{\mathcal{D}_{\zeta}} \leq \sigma,
    \label{eq:short-time_TUR}
\end{equation}
where $j_{\zeta} \coloneq \lim_{\tau \to 0} \langle J_{\zeta}[t, t+\tau] \rangle/\tau = \langle D \zeta, v \rangle_{\rho_t}$ is the instantaneous ensemble average of the current.
The denominator in Eq.~\eqref{eq:short-time_TUR} is the time-rescaled variance of the current and is given by $\mathcal{D}_{\zeta} \coloneq \lim_{\tau \to 0} \mathrm{Var}[J_{\zeta}[t, t+\tau]]/ (2 \tau) = \|D \zeta\|_{\rho_t}^2$.
The details of these quantities are given in Appendix~\ref{sec:details_instantaneous_current_fluctuation}.

The orthogonality of the excess--rotational--topological decomposition in Eqs.~\eqref{eq:closed_topological_decomposition_v} and~\eqref{eq:closed_topological_EPR_decomposition} allows us to derive a refined version of the TUR called the projective TUR~\cite{Kamijima2023-ty}.
By decomposing the current into a sum of the excess, rotational, and topological components, we obtain
\begin{equation}
    \frac{(j_{\zeta}^{\mathrm{ex}})^2}{\sigma_{\mathrm{ex}}} + \frac{(j_{\zeta}^{\mathrm{rot}})^2}{\sigma_{\mathrm{rot}}} +  \frac{(j_{\zeta}^{\mathrm{topo}})^2}{\sigma_{\mathrm{topo}}} \leq \mathcal{D}_{\zeta},
    \label{eq:projective_TUR}
\end{equation}
where $j_{\zeta}^{\alpha} = \langle D \zeta, v_{\alpha} \rangle_{\rho_t}$ denotes the $\alpha$ component of the instantaneous current, with $\alpha \in \{\mathrm{ex}, \mathrm{rot}, \mathrm{topo}\}$.
Here and in what follows, terms with $\sigma_{\alpha}=0$ are understood to vanish, since $\sigma_{\alpha}=0$ implies $v_{\alpha}=0$ and hence $j_{\zeta}^{\alpha}=0$.
Equation~\eqref{eq:projective_TUR} shows that, for a given current fluctuation $\mathcal{D}_{\zeta}$, the three ratios $(j_{\zeta}^{\alpha})^2/\sigma_{\alpha}$ obey a single joint constraint and hence cannot all be large at once.
Retaining a single term in Eq.~\eqref{eq:projective_TUR} yields a nontrivial lower bound on each component,
\begin{equation}
    \frac{(j_{\zeta}^{\alpha})^2}{\mathcal{D}_{\zeta}} \leq \sigma_{\alpha},\quad \alpha \in \{\mathrm{ex}, \mathrm{rot}, \mathrm{topo}\},
    \label{eq:corollary_projective_TUR}
\end{equation}
which implies that each nonzero current certifies a positive lower bound on the corresponding EPR.
In particular, a nonvanishing topological current with finite $\mathcal{D}_{\zeta}$ certifies genuinely topological dissipation.
We note that Eq.~\eqref{eq:corollary_projective_TUR} for the excess EPR and its counterpart for the housekeeping EPR were derived in Ref.~\cite{Dechant2022-al}.
Here, we derive analogous bounds for the rotational and topological EPRs.

Equation~\eqref{eq:projective_TUR} is indeed tighter than Eq.~\eqref{eq:short-time_TUR}.
To see this, apply the Cauchy--Schwarz inequality to $j_{\zeta}=\sum_{\alpha}j_{\zeta}^{\alpha}$ and use Eq.~\eqref{eq:projective_TUR}:
\begin{align}
    \begin{split}
        (j_{\zeta})^2 &= \left(\sum_{\alpha \colon \sigma_{\alpha} \neq 0} \sqrt{\sigma_{\alpha}} \frac{j_{\zeta}^{\alpha}}{\sqrt{\sigma_{\alpha}}}\right)^2 \\
                    &\leq \left(\sum_{\alpha \colon \sigma_{\alpha} \neq 0} \sigma_{\alpha}\right) \left(\sum_{\alpha \colon \sigma_{\alpha} \neq 0} \frac{(j_{\zeta}^{\alpha})^2}{\sigma_{\alpha}}\right)\\
                    &\leq \sigma \mathcal{D}_{\zeta}.
    \end{split}
\end{align}

Equation~\eqref{eq:projective_TUR} follows from the nonnegativity of the squared norm of the residual vector:
\begin{align}
    \begin{split}
        0 &\leq \left\|D \zeta - \sum_{\alpha \colon \sigma_{\alpha} \neq 0} \frac{j_{\zeta}^\alpha}{\sigma_{\alpha}} v_{\alpha}\right\|^2_{\rho_t}\\
          &= \|D \zeta\|^2_{\rho_t} - 2 \sum_{\alpha \colon \sigma_{\alpha} \neq 0} \frac{j_{\zeta}^\alpha}{\sigma_{\alpha}} \langle D \zeta, v_{\alpha}\rangle_{\rho_t}\\
          &\phantom{=} + \sum_{\alpha \colon \sigma_{\alpha} \neq 0} \frac{(j_{\zeta}^\alpha)^2}{(\sigma_{\alpha})^2} \|v_{\alpha}\|^2_{\rho_t}\\
          &= \mathcal{D}_{\zeta} - \sum_{\alpha \colon \sigma_{\alpha} \neq 0} \frac{(j_{\zeta}^\alpha)^2}{\sigma_{\alpha}},
    \end{split}
    \label{eq:derivation_projective_TUR}
\end{align}
where we used the mutual orthogonality of $v_{\mathrm{ex}}$, $v_{\mathrm{rot}}$, and $v_{\mathrm{topo}}$.
Rearranging Eq.~\eqref{eq:derivation_projective_TUR} gives Eq.~\eqref{eq:projective_TUR}.

The TUR has been used to estimate the EPR from short-time current fluctuations~\cite{Manikandan2020-sk, Van-Vu2020-yn, Otsubo2020-fb, Otsubo2022-yv, Das2026-ff}.
For overdamped Langevin systems, the choice $\zeta_{\mu}\propto(D^{-1})_{\mu\nu}v^{\nu}$ saturates Eq.~\eqref{eq:short-time_TUR}, so that the bound gives the EPR exactly~\cite{Otsubo2020-fb}.
Reference~\cite{Kamijima2023-ty} demonstrated that the excess and housekeeping EPRs can be estimated separately by decomposing an arbitrary current into the corresponding components.
The topological EPR can likewise be estimated from trajectory data in the steady state, where $v_{\mathrm{ex}} = 0$.
If $\zeta \in \operatorname{Ker}\dd_1$ satisfies $\|D\zeta\|_{\rho_t} < \infty$, then $j_{\zeta}^{\mathrm{rot}} = 0$, because $v_{\mathrm{rot}}$ is orthogonal to $D\operatorname{Ker}\dd_1$ by the definition of $v_{\mathrm{topo}}$.
The measured current thus equals its topological projection,
$j_{\zeta} = j_{\zeta}^{\mathrm{topo}}$, and Eq.~\eqref{eq:corollary_projective_TUR} gives
\begin{equation}
    \frac{(j_{\zeta})^2}{\mathcal{D}_{\zeta}} \leq \sigma_{\mathrm{topo}},
    \label{eq:topological_TUR}
\end{equation}
whose left-hand side can be evaluated from trajectory data alone.
By Eq.~\eqref{eq:cohomology_pairing}, $j_{\zeta}$ depends only on the (reduced) cohomology class of $\zeta$, so a nontrivial bound requires $[\zeta] \neq 0$, whereas $\mathcal{D}_{\zeta}$ can be minimized over representatives of the class.
Comparison with the variational formula~\eqref{eq:topological_EPR} shows that the bound becomes an equality upon optimization,
$\sigma_{\mathrm{topo}} = \sup_{\zeta \in \operatorname{Ker}\dd_1,\ 0 < \mathcal{D}_{\zeta} < \infty} (j_{\zeta})^2/\mathcal{D}_{\zeta}$.
For the example of a two-dimensional plane with a hole in Sec.~\ref{subsec:Example_2}, the choice $\zeta = \dd_0\theta/(2\pi)$, whose current is the angular displacement divided by $2\pi$, attains this supremum, so that the short-time statistics yield the topological EPR exactly.

\section{Summary and outlook}\label{sec:Summary_and_Outlook}
In this paper, we have developed an excess--rotational--topological decomposition of the EPR for overdamped Langevin systems on Riemannian manifolds.
After formulating the housekeeping--excess decomposition of the EPR on general Riemannian manifolds with the inverse diffusion tensor as the metric,
we have shown that the housekeeping part splits orthogonally into a rotational part, describing local circulation, and a topological part, describing circulation around noncontractible cycles.
On closed manifolds, the topological velocity lies in the space of weighted harmonic fields, whose dimension equals the first Betti number.
On noncompact manifolds or manifolds with boundary, we have extracted the topological mean local velocity and the topological EPR by projecting the housekeeping velocity onto $D \operatorname{Ker} \dd_1$, motivated by the quotient structure of the de Rham cohomology.
This construction also reveals that it is the reduced cohomology, rather than the de Rham cohomology, that determines the topological structure of the EPR (Appendix~\ref{sec:Details_general_case_topological_decomposition_EPR}).
While we have focused on the Maes--Neto\v{c}n\'{y} decomposition in the main text,
the same construction applies whenever the housekeeping mean local velocity leaves a reference state invariant.
This construction covers the Hatano--Sasa decomposition as a special case by choosing the reference state as the instantaneous steady state.

We remark that the topological EPR is not itself a topological invariant.
On closed manifolds, the number of independent topological components equals the first Betti number $b_1$ and is thus fixed by the topology of $M$ alone, whereas their magnitudes depend on $\rho_t$, $D$, and the drift $KF$.
On noncompact manifolds, the number is instead given by $\dim\overline{\mathcal{H}}_{\mathrm{dR}}^1 \leq b_1$, which can itself depend on $\rho_t$ and $D$ through the norm, as illustrated in Appendix~\ref{sec:Details_general_case_topological_decomposition_EPR}.
The examples illustrate the dependence of the magnitudes on these quantities.
On a flat torus with uniform probability density, the topological part is exactly the spatially averaged velocity.
On a plane with a hole, the excess EPR relaxes to zero while the topological EPR remains positive in the nonequilibrium steady state.

The topological EPR can be expressed as a sum of products of cycle affinities and cycle currents, in analogy with Schnakenberg's network theory~\cite{Schnakenberg1976-qu}.
In contrast to networks, where every independent cycle contributes, only noncontractible cycles contribute in the continuum.
As for our excess--rotational--topological decomposition, contractible circulations are absorbed into the rotational part.

We derived a projective TUR that constrains the excess, rotational, and topological components of the EPR jointly.
The projective TUR yields a tighter bound than the short-time TUR, and a nonvanishing $j_{\zeta}^{\mathrm{topo}}$ certifies positive topological dissipation.
In the steady state, the current generated by any closed one-form of finite norm equals its topological projection, so that the topological EPR can be estimated from trajectory data.
For the plane with a hole, which is experimentally realizable with colloidal particles in ring-shaped optical traps~\cite{Roichman2008-bx}, the winding statistics yield it exactly.

The excess--rotational--topological decomposition can be extended to discrete systems, building on the housekeeping--excess decomposition of Ref.~\cite{Yoshimura2023-zh}.
This can be done via Hodge theory on graphs~\cite{Jiang2011-pb, Lim2020-hn,Schaub2021-zn}.
There, however, defining the rotational part requires specifying which cycles bound 2-cells, such as some triangles or 3-cliques, whose choice is not unique.
If we do not fill any triangles, the rotational part vanishes and the topological part coincides with the housekeeping part.
Identifying the physically natural choice for a given system remains an open problem.

Several directions remain open.
On time-dependent manifolds~\cite{Nagase2026-px}, a change of topology, such as the appearance or disappearance of a hole, changes the first Betti number discontinuously.
How the dissipation is redistributed between the rotational and topological parts across such a transition is an open question.
Another interesting direction is to explore the role of topology in nonequilibrium systems beyond overdamped Langevin dynamics.
For reaction--diffusion systems~\cite{Falasco2018-uc, Avanzini2019-kd}, the geometry and topology of the underlying space are known to affect pattern formation~\cite{Plaza2004-yw, Davidsen2004-om, Dierckx2013-dd, Nishide2022-ll}.
The housekeeping--excess decomposition of Ref.~\cite{Nagayama2025-ew} provides a natural starting point for relating topology, pattern formation, and entropy production.
In active matter~\cite{Nardini2017-hn, Bowick2022-uz, Bebon2025-qa}, topology in real and momentum space has attracted increasing attention~\cite{Shankar2022-wv, Sone2026-ex}, whereas its relation to the entropy production remains unclear.
Relativistic stochastic dynamics in curved spacetime~\cite{Cai2023-tl,Cai2023-lf} offers yet another setting in which the topology of the underlying spacetime may be relevant for the decomposition.
Finally, thermodynamic bounds involving the topological EPR may help characterize biological processes organized around cycles, such as rotary motors~\cite{Lathouwers2020-qp} and cyclic biochemical networks~\cite{Murugan2017-xy, Zheng2024-cn, Cao2025-fj}.
The notion of topology in Refs.~\cite{Murugan2017-xy, Zheng2024-cn}, based on the band structure of the generator, differs from the cohomological one used here, and relating the two is an interesting question.

\section*{Acknowledgments}
We thank Isaac Layton for valuable discussions.
This work was supported by JST ERATO Grant No. JPMJER2302, Japan, and in part with funding from Google.org.
K.T. and R.N. were supported by the World-leading Innovative Graduate Study Program for Materials Research, Information, and Technology (MERIT-WINGS) of the University of Tokyo.
R.N. was supported by JSPS KAKENHI Grant No. JP26KJ0820.
S.A. was supported by the Toyota Riken Overseas Fellowship.
S.S. was supported by JSPS KAKENHI Grant No. JP26K17047.
T.S. was supported by JST CREST Grant No. JPMJCR20C1 and by the Institute for AI and Beyond of the University of Tokyo.

\section*{AI use disclosure}
We used OpenAI's ChatGPT (GPT-5.5 Pro, GPT-5.6 Sol GPT-6 Astra, and GPT-6.2 Astra) to assist with the mathematical derivations and ChatGPT (GPT-5.6 Sol and GPT-6 Astra) to assist with the development of the numerical code.
We also used ChatGPT (GPT-6 Astra, GPT-6.2 Astra, and GPT-6.3 Astra) and Anthropic's Claude (Opus 5.5 and Fable 5.2) to assist with the writing of the manuscript.
We directed the use of the AI tool, independently verified the mathematical derivations, reviewed and tested the generated code, and reviewed the manuscript.
We take full responsibility for the content and results presented in this work.

\section*{Data availability}
The numerical code used to produce the results in Fig~\ref{fig:example_hole} is available at~\cite{github}.

\appendix

\section{Fokker--Planck equation with respect to a different volume element}\label{sec:Fokker--Planck_equation_different_volume_element}
In this appendix, we consider the case where the manifold $M$ is equipped with a Riemannian metric $g_{\mu \nu}$ different from the inverse diffusion tensor.
We show that, even in such a case, the setting can always be reduced to that of $(D^{-1})_{\mu \nu}$ by changing the volume element and modifying the force accordingly.

We begin with the Fokker--Planck equation for $p_t$, which is the probability density with respect to the volume element $\mathrm{dvol}_g = \sqrt{\abs{g}} \, \dd^d x$ associated with $g$:
\begin{equation}
    \partial_t p_t = - \tilde{\nabla}_{\mu} (\tilde{v}^{\mu} p_t),\quad \tilde{v}^{\mu} = K^{\mu \nu} \tilde{F}_{\nu} - D^{\mu \nu} \tilde{\nabla}_{\nu} \ln p_t,
    \label{eq:Fokker--Planck-g}
\end{equation}
where $\tilde{\nabla}_{\nu}$ is the covariant derivative with respect to the metric $g$.
The EPR in this case is given by~\cite{Miller2025-hl}
\begin{equation}
    \sigma = \int_M \tilde{v}^{\mu} (D^{-1})_{\mu \nu} \tilde{v}^{\nu} p_t\, \mathrm{dvol}_{g}.
    \label{eq:EPR_g}
\end{equation}
We first change the volume element from the one associated with $g$ to the one associated with $D^{-1}$.
The probability densities are related via
\begin{equation}
    \rho_t = p_t \frac{\mathrm{dvol}_g}{\mathrm{dvol}_{D^{-1}}}.
    \label{eq:densityTransform}
\end{equation}
Substituting this equation into Eq.~\eqref{eq:EPR_g}, we have
\begin{equation}
    \sigma = \int_M \tilde{v}^{\mu} (D^{-1})_{\mu \nu} \tilde{v}^{\nu} \rho_t\, \mathrm{dvol}_{D^{-1}}.
\end{equation}

Next, we show that the Fokker--Planck equation~\eqref{eq:Fokker--Planck} for the probability density $\rho_t$ associated with the volume element $\mathrm{dvol}_{D^{-1}}$ relates to Eq.~\eqref{eq:Fokker--Planck-g} via
\begin{equation}
    v^{\mu} = \tilde{v}^{\mu}, \quad F_{\nu} = \tilde{F}_{\nu} + (K^{-1})_{\nu\lambda} D^{\lambda \rho} \nabla_{\rho} \ln \frac{\mathrm{dvol}_g}{\mathrm{dvol}_{D^{-1}}}.
    \label{eq:velocity_force_transform}
\end{equation}
To show this, we substitute $p_t = \rho_t \sqrt{\abs{D^{-1}}/\abs{g}}$ from Eq.~\eqref{eq:densityTransform} into the Fokker--Planck equation~\eqref{eq:Fokker--Planck-g} for $p_t$, obtaining
\begin{equation}
    \sqrt{\frac{\abs{D^{-1}}}{\abs{g}}} \partial_t \rho_t = - \tilde{\nabla}_{\mu} \left(\tilde{v}^{\mu} \rho_t \sqrt{\frac{\abs{D^{-1}}}{\abs{g}}}\right).
\end{equation}
By multiplying both sides by $\sqrt{\abs{g}/\abs{D^{-1}}}$, we have
\begin{align}
    \begin{split}
        \partial_t \rho_t &= - \tilde{\nabla}_{\mu} \left(\tilde{v}^{\mu} \rho_t\right) - \tilde{v}^{\mu} \rho_t \tilde{\nabla}_{\mu} \ln \sqrt{\frac{\abs{D^{-1}}}{\abs{g}}}\\
                               &= - \tilde{\nabla}_{\mu} \left(\tilde{v}^{\mu} \rho_t\right) - \tilde{v}^{\mu} \rho_t (\Gamma^{\nu}_{\mu \nu} - \tilde{\Gamma}^{\nu}_{\mu \nu})\\
                               &= - \partial_{\mu} \left(\tilde{v}^{\mu} \rho_t\right) - \tilde{v}^{\mu} \rho_t \Gamma^{\nu}_{\mu \nu}\\
                               &= - \nabla_{\mu} \left(\tilde{v}^{\mu} \rho_t \right).
    \end{split}
\end{align}
Here, we used the relation $\tilde{\nabla}_{\mu} \ln \sqrt{\abs{D^{-1}}/\abs{g}} = \partial_{\mu} \ln \sqrt{\abs{D^{-1}}/\abs{g}} = \Gamma^{\nu}_{\nu \mu} - \tilde{\Gamma}^{\nu}_{\nu \mu}$.
Thus, we obtain $v^{\mu} = \tilde{v}^{\mu}$.
With this relation, substituting Eq.~\eqref{eq:densityTransform} into the expression for $\tilde{v}^{\mu}$ gives the relation between forces in Eq.~\eqref{eq:velocity_force_transform}.

\section{The orthogonal complement of \texorpdfstring{$V_{\rho_t}$}{V\_rho\_t}}\label{sec:orthogonal_complement_of_V_rho_t}
Here, we show that the orthogonal complement of $V_{\rho_t}$ is given by
\begin{equation}
    (V_{\rho_t})^{\perp} = \overline{D \operatorname{Im} \dd_0} = \overline{\{w \mid w^{\mu} = D^{\mu \nu} \partial_{\nu} \phi, \exists \phi \}}.
\end{equation}
Let $\tilde{V}_{\rho_t} = \{u \mid \langle D \dd_0 \phi, u \rangle_{\rho_t} = 0, \forall \phi \}$ be the set of all vector fields $u$ that are orthogonal to $D \dd_0 \phi$ for any potential $\phi$.
For any $u \in \tilde{V}_{\rho_t}$ and $\phi$, we have
\begin{align}
    \begin{split}
        0 &= \langle D \dd_0 \phi, u \rangle_{\rho_t}\\
          &= \int_{M} (D^{\mu \lambda} \nabla_{\lambda} \phi) (D^{-1})_{\mu \nu} u^{\nu} \rho_{t} \, \mathrm{dvol}_{D^{-1}} \\
          &= - \int_{M} \phi \nabla_{\nu} (u^{\nu} \rho_{t})\, \mathrm{dvol}_{D^{-1}}\\
          &\phantom{=} + \int_{\partial M} \phi n_{\nu} u^{\nu} \rho_{t} \, \dd S.
    \end{split}
\end{align}
Here, the last term is present when $M$ has a boundary, and $n_{\nu}$ and $\dd S$ denote the outward normal vector and the volume element on $\partial M$, respectively.
Thus, we have $\nabla_{\nu} (u^{\nu} \rho_{t}) = 0$ in $M$ and $n_{\nu} u^{\nu} = 0$ on $\partial M$, and hence $u \in V_{\rho_t}$.

Conversely, for any $u \in V_{\rho_t}$, we can similarly show that $u \in \tilde{V}_{\rho_t}$.
It follows that $\tilde{V}_{\rho_t} = V_{\rho_t}$, and we have $(V_{\rho_t})^{\perp} = (\tilde{V}_{\rho_t})^{\perp} = ((D \operatorname{Im} \dd_0)^{\perp})^{\perp} = \overline{D \operatorname{Im} \dd_0}$.

\section{Excess--rotational--topological decomposition of the EPR for general housekeeping--excess decompositions}\label{sec:general_topological_decomposition_of_EPR}
In this appendix, we show that the excess--rotational--topological decomposition of the EPR can be generalized so that the state $\rho_{\mathrm{ref}}$ preserved by the housekeeping mean local velocity is not necessarily the current state $\rho_t$.
The strategy is to express the EPR as a squared norm with an inner product depending on the reference state $\rho_{\mathrm{ref}}$.
Once a suitable inner product is chosen, an excess--rotational--topological decomposition of the EPR can be obtained by the same argument as in Secs.~\ref{sec:Topological_decomposition_of_EPR_closed_manifolds} and~\ref{sec:Topological_decomposition_EPR_general_case}.

To this end, we write the EPR using the probability current $J^{\mu} = v^{\mu} \rho_t$ and the reference state $\rho_{\mathrm{ref}}$ as
\begin{align}
    \begin{split}
        \sigma &= \int_M \frac{J^{\mu} (D^{-1})_{\mu \nu} J^{\nu}}{\rho_t}\, \mathrm{dvol}_{D^{-1}}\\
               &= \int_M \left(\frac{J^{\mu}}{\rho_{\mathrm{ref}}}\right) (D^{-1})_{\mu \nu} \left(\frac{J^{\nu}}{\rho_{\mathrm{ref}}}\right) \frac{\rho_{\mathrm{ref}}^2}{\rho_t}\, \mathrm{dvol}_{D^{-1}}\\
               &= \left\|\frac{J}{\rho_{\mathrm{ref}}}\right\|_{\frac{\rho_{\mathrm{ref}}^2}{\rho_t}}^2.
    \end{split}
    \label{eq:EPR_reference}
\end{align}
Here, $\|\cdot\|_{\frac{\rho_{\mathrm{ref}}^2}{\rho_t}}$ denotes the norm with respect to the inner product
\begin{align}
    \begin{split}
        \langle u, v \rangle_{\frac{\rho_{\mathrm{ref}}^2}{\rho_t}} &\coloneq \int_M u^{\mu} (D^{-1})_{\mu \nu} v^{\nu} \frac{\rho_{\mathrm{ref}}^2}{\rho_t}\, \mathrm{dvol}_{D^{-1}}\\
        &= \left\langle\frac{\rho_{\mathrm{ref}}}{\rho_t}u, \frac{\rho_{\mathrm{ref}}}{\rho_t}v \right\rangle_{\rho_t}.
    \end{split}
    \label{eq:inner_product_reference}
\end{align}
Following the expression of the EPR in Eq.~\eqref{eq:EPR_reference},
we decompose the probability current divided by the reference state, $J^{\mu}/ \rho_{\mathrm{ref}}$, instead of the mean local velocity $v^{\mu} = J^{\mu}/\rho_t$.
To apply the construction in Sec.~\ref{sec:Topological_decomposition_EPR_general_case}, which covers compact and noncompact manifolds with or without boundary,
we first establish the analogue of Eq.~\eqref{eq:cohomology_pairing} for the inner product~\eqref{eq:inner_product_reference}.
For this purpose, we derive the orthogonal complement of the space of gradient fields $D \operatorname{Im} \dd_0$.
Since
\begin{equation}
    u \in V_{\rho_{\mathrm{ref}}} \iff \frac{\rho_{\mathrm{ref}}}{\rho_t}u \in V_{\rho_t},
\end{equation}
we have
\begin{equation}
    V_{\rho_{\mathrm{ref}}} = \frac{\rho_t}{\rho_{\mathrm{ref}}}V_{\rho_t}.
\end{equation}
Together with Eq.~\eqref{eq:inner_product_reference}, the result of Appendix~\ref{sec:orthogonal_complement_of_V_rho_t} therefore gives
\begin{equation}
    (D \operatorname{Im} \dd_0)^\perp = \frac{\rho_t}{\rho_{\mathrm{ref}}}V_{\rho_{\mathrm{ref}}},
    \label{eq:D_Im_d_0_perp}
\end{equation}
where orthogonality is taken with respect to the inner product in Eq.~\eqref{eq:inner_product_reference}.

Then, the ratio $J^\mu / \rho_{\mathrm{ref}}$ is orthogonally decomposed into the excess and housekeeping parts with respect to the inner product in Eq.~\eqref{eq:inner_product_reference}:
\begin{equation}
    \frac{J^{\mu}}{\rho_{\mathrm{ref}}} = \left(\frac{J^{\mu}}{\rho_{\mathrm{ref}}}\right)_{\mathrm{ex}} + \left(\frac{J^{\mu}}{\rho_{\mathrm{ref}}}\right)_{\mathrm{hk}}.
\end{equation}
Since the housekeeping part is orthogonal to all gradient fields, its inner product with $D\gamma$ is unchanged under $\gamma \mapsto \gamma+\dd_0\phi$, as in Eq.~\eqref{eq:cohomology_pairing}.
We then obtain the topological part by projecting the housekeeping part onto $D\operatorname{Ker}\dd_1$, and the rotational part as the remainder.
This gives the excess--rotational--topological decomposition of $J^{\mu}/\rho_{\mathrm{ref}}$:
\begin{equation}
    \frac{J^{\mu}}{\rho_{\mathrm{ref}}} = \left(\frac{J^{\mu}}{\rho_{\mathrm{ref}}}\right)_{\mathrm{ex}} + \left(\frac{J^{\mu}}{\rho_{\mathrm{ref}}}\right)_{\mathrm{rot}} + \left(\frac{J^{\mu}}{\rho_{\mathrm{ref}}}\right)_{\mathrm{topo}}.
\end{equation}
Returning to the mean local velocity, we obtain its corresponding components as
\begin{equation}
    v_\alpha^{\mu} \coloneqq \frac{\rho_{\mathrm{ref}}}{\rho_t} \left(\frac{J^{\mu}}{\rho_{\mathrm{ref}}}\right)_\alpha,\quad
    \alpha \in \{\mathrm{ex},\mathrm{rot},\mathrm{topo}\}.
\end{equation}
In particular, by Eq.~\eqref{eq:D_Im_d_0_perp}, the housekeeping component $v_{\mathrm{hk}} = v_{\mathrm{rot}} + v_{\mathrm{topo}}$ belongs to $V_{\rho_{\mathrm{ref}}}$ and thus preserves the reference state $\rho_{\mathrm{ref}}$.
Due to Eq.~\eqref{eq:inner_product_reference} and the mutual orthogonality of $(J^{\mu}/\rho_{\mathrm{ref}})_\alpha$, the components $v_\alpha$ are mutually orthogonal with respect to the original inner product $\langle\cdot,\cdot\rangle_{\rho_t}$.
The EPR is then decomposed as
\begin{align}
    \begin{split}
        \sigma &= \sigma_{\mathrm{ex}} + \sigma_{\mathrm{rot}} + \sigma_{\mathrm{topo}},\\
        \sigma_{\alpha} &= \left\|\left(\frac{J}{\rho_{\mathrm{ref}}}\right)_{\alpha}\right\|_{\frac{\rho_{\mathrm{ref}}^2}{\rho_t}}^2 = \|v_{\alpha}\|^2_{\rho_t}.
    \end{split}
\end{align}
Using Eq.~\eqref{eq:inner_product_reference} and the identity
\begin{equation}
    \left\langle D \eta, \frac{\rho_t}{\rho_{\mathrm{ref}}} u\right\rangle_{\frac{\rho_{\mathrm{ref}}^2}{\rho_t}} = \left\langle D \eta, u \right\rangle_{\rho_{\mathrm{ref}}},
\end{equation}
we obtain natural generalizations of the variational characterizations of each component:
\begin{align}
    \begin{split}
        \sigma_{\mathrm{hk}} &= \sup_{u \in V_{\rho_{\mathrm{ref}}},\ \|u\|_{\rho_t} \leq 1} \langle v, u \rangle_{\rho_t}^2\\
        &= \inf_{w \in \frac{\rho_{\mathrm{ref}}}{\rho_t} D \operatorname{Im} \dd_0} \|v - w\|_{\rho_t}^2,
    \end{split}\\
    \begin{split}
        \sigma_{\mathrm{ex}} &= \inf_{u \in V_{\rho_{\mathrm{ref}}}} \|v - u\|_{\rho_t}^2\\
        &= \sup_{w \in \frac{\rho_{\mathrm{ref}}}{\rho_t} D \operatorname{Im} \dd_0,\ \|w\|_{\rho_t} \leq 1} \langle v, w \rangle_{\rho_t}^2,
    \end{split}\\
    \begin{split}
        \sigma_{\mathrm{topo}} &= \sup_{\gamma \in \operatorname{Ker} \dd_1,\ \|D \gamma \|_{\frac{\rho_{\mathrm{ref}}^2}{\rho_t}}\leq 1} \langle D \gamma, v_{\mathrm{hk}} \rangle_{\rho_{\mathrm{ref}}}^2 \\
        &= \inf_{\substack{u \in V_{\rho_{\mathrm{ref}}},\\ \langle D \eta, u \rangle_{\rho_{\mathrm{ref}}} = 0,\ \forall [\eta] \in \mathcal{H}_{\mathrm{dR}}^1}} \|v_{\mathrm{hk}} - u\|_{\rho_t}^2.
    \end{split}
\end{align}

The components $v_{\alpha}$ generally depend on the reference state $\rho_{\mathrm{ref}}$.
When the reference state is chosen as the instantaneous state $\rho_{\mathrm{ref}} = \rho_t$, the inner product~\eqref{eq:inner_product_reference} and the decomposition reduce to those in the main text.

The decomposition in this section covers the Hatano--Sasa decomposition~\cite{Hatano2001-me} as a special case.
To obtain the Hatano--Sasa decomposition, we choose the reference state as the instantaneous steady state $\rho_{\mathrm{ss}}$ that satisfies
\begin{equation}
    0 = - \nabla_\mu ( \rho_{\mathrm{ss}} v_{\mathrm{ss}}^{\mu} ),\quad
    v_{\mathrm{ss}}^{\mu} \coloneq K^{\mu\nu}F_\nu-D^{\mu\nu}\nabla_\nu\ln\rho_{\mathrm{ss}},
\end{equation}
where $v_{\mathrm{ss}}$ denotes the steady-state velocity.
The steady-state velocity therefore belongs to $V_{\rho_{\mathrm{ss}}}$.
Using $J^\mu = \rho_t v^\mu$, we have
\begin{equation}
    \frac{J^\mu}{\rho_{\mathrm{ss}}}
    = \frac{\rho_t}{\rho_{\mathrm{ss}}}v_{\mathrm{ss}}^\mu - D^{\mu\nu}\nabla_\nu \left(\frac{\rho_t}{\rho_{\mathrm{ss}}}\right).
\end{equation}
By Eq.~\eqref{eq:D_Im_d_0_perp}, the first term on the right-hand side is orthogonal to all gradient fields under the inner product weighted by $\rho_{\mathrm{ss}}^2 / \rho_t$, while the second term is a gradient field.
Therefore, they are the housekeeping and excess parts of $J/\rho_{\mathrm{ss}}$, respectively.
Returning to the mean local velocity, we obtain the Hatano--Sasa decomposition:
\begin{equation}
    v_{\mathrm{hk}}^\mu = v_{\mathrm{ss}}^\mu,
    \quad
    v_{\mathrm{ex}}^\mu = -D^{\mu\nu}\nabla_\nu \ln\left(\frac{\rho_t}{\rho_{\mathrm{ss}}}\right).
\end{equation}
As discussed before, they are mutually orthogonal with respect to the original inner product.

While our decomposition is applicable to a general reference state $\rho_{\mathrm{ref}}$, whether it has a clear physical meaning depends on the choice of $\rho_{\mathrm{ref}}$.
For now, few choices of $\rho_{\mathrm{ref}}$ are known to have a clear physical meaning~\cite{Nagase2026-bn}.
Investigating the other choices of $\rho_{\mathrm{ref}}$ for an excess--rotational--topological decomposition is an interesting direction for future work.

\section{Details of the excess--rotational--topological decomposition in the general case}\label{sec:Details_general_case_topological_decomposition_EPR}
In this appendix, we prove the dual variational formula~\eqref{eq:topological_EPR_dual} and present an example in which the topological EPR vanishes even though a cycle current is nonzero.

\subsection{Proof of the dual variational formula for the topological EPR}
To prove the dual variational formula~\eqref{eq:topological_EPR_dual}, we use the identity for any one-form $\gamma$ and any smooth antisymmetric tensor field $\beta$ compactly supported in the interior of $M$:
\begin{align}
    \int_M (\dd_1 \gamma)_{\mu \nu} \beta^{\mu \nu} \rho_t\, \mathrm{dvol}_{D^{-1}}= \langle D \gamma, u_{\beta} \rangle_{\rho_t},
    \label{eq:identity}
\end{align}
where $u_{\beta}^{\mu} \coloneq \frac{1}{\rho_t} \nabla_{\nu} (\beta^{\mu \nu} \rho_t)$.
We denote the space of such fields $u_{\beta}$ by $\mathcal{R}$.

The left-hand side of Eq.~\eqref{eq:identity} vanishes for every such $\beta$ if and only if $\gamma \in \operatorname{Ker} \dd_1$.
Indeed, if $\dd_1 \gamma$ is nonzero in some region, we can choose $\beta$ to approximate $D^{\mu \lambda} D^{\nu \sigma}(\dd_1 \gamma)_{\lambda \sigma}$ sufficiently closely in an open set $U$ while vanishing outside $U$, so that the integral is strictly positive.
Therefore, we have $D \operatorname{Ker} \dd_1 = \mathcal{R}^\perp$.
The duality between the orthogonal subspaces then gives
\begin{align}
    \begin{split}
        \sigma_{\mathrm{topo}}
        &= \sup_{w \in \mathcal{R}^\perp,\ \|w\|_{\rho_t} \leq 1} \langle v_{\mathrm{hk}}, w \rangle_{\rho_t}^2\\
        &= \inf_{u \in \overline{\mathcal{R}}} \|v_{\mathrm{hk}} - u\|_{\rho_t}^2.
    \end{split}
\end{align}
We now show that the closure of the admissible set in Eq.~\eqref{eq:topological_EPR_dual} coincides with $\overline{\mathcal{R}}$.
The constraints $\langle D \eta, u \rangle_{\rho_t} = 0$ for all $[\eta] \in \mathcal{H}_{\mathrm{dR}}^1$ imply that every admissible $u$ belongs to the orthogonal complement $(D \operatorname{Ker} \dd_1)^\perp = \overline{\mathcal{R}}$.
Conversely, every $u_{\beta} \in \mathcal{R}$ belongs to $V_{\rho_t}$ because $\beta$ is antisymmetric and compactly supported in the interior of $M$.
By Eq.~\eqref{eq:identity}, it also satisfies $\langle D \eta, u_{\beta} \rangle_{\rho_t} = 0$ for all $[\eta] \in \mathcal{H}_{\mathrm{dR}}^1$, irrespective of whether $\|D \eta\|_{\rho_t}$ is finite.
Thus, the admissible set contains $\mathcal{R}$ and is contained in $\overline{\mathcal{R}}$, which completes the proof of Eq.~\eqref{eq:topological_EPR_dual}.

\subsection{An example of vanishing topological EPR despite a nonzero cycle current}
We present an example in which the topological EPR vanishes even though the cycle current around a noncontractible cycle is nonzero.
We also construct a sequence of rotational velocities that converges to such a velocity at every point, and show that such a cycle current is not continuous with respect to the EPR norm.

We consider $M=\mathbb{R}\times S^1$ with coordinates $(x^1, x^2) = (r,\theta)$, equipped with the metric $D^{-1} = (\dd r)^2 + e^{-2 \sqrt{1+r^2}}(\dd \theta)^2$.
Thus, $D^{11}=1$, $D^{22}=e^{2 \sqrt{1+r^2}}$, $D^{12} = D^{21} =0$, and $\mathrm{dvol}_{D^{-1}}=e^{-\sqrt{1+r^2}}\,\dd r\,\dd\theta$.
The mean local velocity is given by $v^1=0$ and $v^2 = f(r) \coloneq \omega e^{\sqrt{1 + r^2}}/\cosh^2 r$ with $\omega>0$.
This mean local velocity is generated, for example, by the mobility $K^{\mu\nu}=D^{\mu\nu}/(k_{\mathrm{B}}T)$ and the external force $F_1=0$, $F_2=k_{\mathrm{B}}T e^{-2\sqrt{1+r^2}}f(r)$ for a system in contact with a heat bath at temperature $T$.
In this setup, the uniform distribution $1 / \mathrm{vol}_{D^{-1}}(M)$ is normalizable because $M$ has finite volume, and it is stationary because $\nabla_\mu v^\mu=0$.
We take $\rho_t$ to be this stationary state.
Since $\nabla_\mu(v^\mu\rho_t)=0$, we have $v_{\mathrm{hk}}=v$ and $v_{\mathrm{ex}}=0$,
and the EPR is given by
\begin{align}
    \begin{split}
        \sigma &= \sigma_{\mathrm{hk}}\\
        &= \frac{2\pi}{\mathrm{vol}_{D^{-1}}(M)}\int_{\mathbb{R}} f(r)^2 e^{-3 \sqrt{1+r^2}}\,\dd r>0.
    \end{split}
\end{align}

To evaluate the topological EPR, let us consider the one-form $\gamma = \gamma_1(r, \theta) \, \dd r + \gamma_2(r, \theta) \, \dd \theta$ satisfying $\dd_1 \gamma = 0$.
Since $\dd_1 \gamma = 0$ implies $\partial_1 \gamma_2 = \partial_2 \gamma_1$,
\begin{align}
    \begin{split}
        \dv{r} \int_0^{2\pi} \gamma_2(r, \theta) \, \dd \theta
        &= \int_0^{2\pi} \partial_1 \gamma_2(r, \theta) \, \dd \theta\\
        &= \int_0^{2\pi} \partial_2 \gamma_1(r, \theta) \, \dd \theta\\
        &=  0.
    \end{split}
\end{align}
Thus, the normalized circulation $c \coloneq (2\pi)^{-1} \int_0^{2\pi} \gamma_2(r, \theta) \, \dd \theta$ is independent of $r$.
If $c\neq0$, dropping the $r$-component and applying the Cauchy--Schwarz inequality in $\theta$, we have
\begin{align}
    \begin{split}
        \|D\gamma\|_{\rho_t}^2 &\geq \frac{1}{\mathrm{vol}_{D^{-1}}(M)} \int_{\mathbb{R}} \int_0^{2 \pi} \gamma_2^2 e^{\sqrt{1+r^2}} \,\dd\theta\,\dd r\\
                               &\geq \frac{2 \pi c^2}{\mathrm{vol}_{D^{-1}}(M)}\int_{\mathbb{R}}e^{\sqrt{1+r^2}}\,\dd r=\infty.
    \end{split}
\end{align}
Hence, every admissible $\gamma$ in Eq.~\eqref{eq:topological_EPR} has $c=0$,
and its pairing with the housekeeping velocity vanishes:
\begin{align}
    \langle D \gamma,v_{\mathrm{hk}} \rangle_{\rho_t} &= \frac{2\pi c}{\mathrm{vol}_{D^{-1}}(M)}\int_{\mathbb{R}} f(r)e^{-\sqrt{1+r^2}}\,\dd r=0.
\end{align}
The variational formula~\eqref{eq:topological_EPR} and the corresponding orthogonal projection therefore yield
\begin{align}
    v_{\mathrm{topo}} &= 0, \qquad \sigma_{\mathrm{topo}}=0,\\
    v_{\mathrm{rot}}  &= v, \qquad \sigma_{\mathrm{rot}}=\sigma>0.
\end{align}

In contrast, the cycle current along the angular cycle $C_1$, whose dual one-form is $\eta^1=\dd\theta/(2\pi)$, is nonzero:
\begin{align}
    \begin{split}
        \mathcal{J}^1 &= \int_M(\eta^1)_\mu v_{\mathrm{hk}}^\mu \rho_t\,\mathrm{dvol}_{D^{-1}}\\
                      &= \frac{1}{\mathrm{vol}_{D^{-1}}(M)} \int_{\mathbb{R}} f(r) e^{-\sqrt{1 + r^2}}\,\dd r\\
                      &= \frac{2 \omega}{\mathrm{vol}_{D^{-1}}(M)},
    \end{split}
\end{align}
although $\|D\eta^1\|_{\rho_t}=\infty$.

To see how $v$ is approximated by local circulation, we explicitly construct a sequence of vector fields $u_n \in V_{\rho_t}$ that converges to $v_{\mathrm{hk}}$ almost everywhere and satisfies $\langle D \gamma, u_n \rangle_{\rho_t} = 0$ for all $n$ and all $\gamma \in \operatorname{Ker} \dd_1$.
Such a sequence can be constructed by approximating $v$ with a smooth cutoff function $\chi(r/n)$:
\begin{gather}
    u_n^1 = 0,\quad u_n^{2} = \omega e^{\sqrt{1 + r^2}} \dv{r} \left[\chi \left(\frac{r}{n}\right) \tanh r\right],\\
    \chi(r) = \begin{cases}
        1 & |r| \leq 1\\
        0 & |r| \geq 2
    \end{cases},
    \quad 0 \leq \chi(r) \leq 1.
\end{gather}
Thus, $u_n$ equals $v$ for $|r| \leq n$, and $u_n \xrightarrow{\text{a.e.}} v$ as $n \to \infty$.
Although $v$ has a nonzero cycle current,
we can show that the cycle current vanishes for every $n$ because the pairing with $\gamma$ vanishes:
\begin{align}
    \begin{split}
        \langle D \gamma, u_n \rangle_{\rho_t}
        &= \frac{1}{\mathrm{vol}_{D^{-1}}(M)} \int_{\mathbb{R}} \int_0^{2\pi} \gamma_2 u_n^2 e^{-\sqrt{1+r^2}}\,\dd\theta\,\dd r\\
        &= \frac{2 \pi c \omega}{\mathrm{vol}_{D^{-1}}(M)} \int_{\mathbb{R}} \dv{r} \left[\chi \left(\frac{r}{n}\right) \tanh r\right]\, \dd r\\
        &= 0.
    \end{split}
\end{align}
Moreover, $u_n$ converges to $v$ in the EPR norm,
which implies that the cycle current is not continuous with respect to the EPR norm.
To see this, we evaluate the EPR norm of the difference:
\begin{align}
    \begin{split}
        &\|v_{\mathrm{hk}} - u_n\|_{\rho_t}^2\\
        &= \frac{1}{\mathrm{vol}_{D^{-1}}(M)} \int_{\mathbb{R}} \int_0^{2\pi} (v_{\mathrm{hk}}^2 - u_n^2)^2 e^{-3\sqrt{1+r^2}}\,\dd\theta\,\dd r\\
        &= \frac{2\pi \omega^2}{\mathrm{vol}_{D^{-1}}(M)}\\
        &\phantom{=}\cdot \int_{\abs{r} \geq n} e^{- \sqrt{1+r^2}}\left[\frac{1}{n} \chi'\left(\frac{r}{n}\right) \tanh r + \frac{\chi\left(\frac{r}{n}\right)-1}{\cosh^2 r}\right]^2\,\dd r.
    \end{split}
\end{align}
The integral is bounded as
\begin{align}
    \begin{split}
        &\int_{\abs{r} \geq n} e^{- \sqrt{1+r^2}}\left[\frac{1}{n} \chi'\left(\frac{r}{n}\right) \tanh r + \frac{\chi\left(\frac{r}{n}\right)-1}{\cosh^2 r}\right]^2\, \dd r\\
        &\leq \int_{\abs{r} \geq n} e^{- \sqrt{1+r^2}}\left(\frac{1}{n} \abs{\chi'\left(\frac{r}{n}\right)} + 1\right)^2\,\dd r\\
        &\leq \left(\frac{1}{n} \left\|\chi'\left(\frac{r}{n}\right)\right\|_{\infty} + 1\right)^2 \int_{\abs{r} \geq n} e^{- \abs{r}}\, \dd r\\
        &= \left(\frac{1}{n} \left\|\chi'\left(\frac{r}{n}\right)\right\|_{\infty} + 1\right)^2 \cdot 2 e^{-n} \\
        &\to 0 \quad (n \to \infty),
    \end{split}
\end{align}
where $\|\cdot\|_{\infty} \coloneq \sup_{r \in \mathbb{R}} |\cdot|$ is the supremum norm.
Thus, $u_n\to v$ in the EPR norm, while $\langle D\eta^1,u_n\rangle_{\rho_t}=0$ does not converge to $\mathcal{J}^1$.

Finally, the vector field $u_n$ belongs to $\mathcal{R}$ because the following antisymmetric tensor field $\beta_n$ satisfies $u_n^\mu = \frac{1}{\rho_t} \nabla_\nu (\beta_n^{\mu \nu} \rho_t)$:
\begin{equation}
    \beta^{11}_n = \beta^{22}_n = 0,\ \beta^{21}_n = - \beta^{12}_n = \omega e^{\sqrt{1 + r^2}} \chi\left(\frac{r}{n}\right) \tanh r.
\end{equation}

In summary, while the cycle current $\mathcal{J}^1$ is nonzero in this example,
it is discontinuous with respect to the EPR norm and does not reliably distinguish topological currents from rotational currents.
Although $C_1$ is noncontractible, it can be regarded as effectively contractible in the sense that the flow itself can be reproduced as the pointwise limit of superpositions of local circulations.

\section{First de Rham cohomology of the plane with a hole}\label{sec:First_de_Rham_cohomology_plane_with_a_hole}
We derive the first de Rham cohomology group $\mathcal{H}^1_{\mathrm{dR}} = \operatorname{Ker} \dd_1 / \operatorname{Im} \dd_0$ for the two-dimensional plane with a circular hole considered in Sec.~\ref{subsec:Example_2}.
Here, $M=[a,\infty)\times S^1$, and the angular coordinate is identified modulo $2\pi$.
The manifold can be continuously contracted in the radial direction onto the circle $r=a$.
Thus, every closed curve is homotopic to an integer number of traversals of this circle, which we denote by $C_1$ and orient in the direction of increasing $\theta$.

To obtain $\mathcal{H}^1_{\mathrm{dR}}$, we first determine $\operatorname{Ker} \dd_1$ by writing an arbitrary one-form as $\gamma=\gamma_1(r,\theta)\,\dd r+\gamma_2(r,\theta)\,\dd \theta$, where both components are $2\pi$-periodic in $\theta$.
The condition $\dd_1\gamma=0$ is equivalent to $\partial_1\gamma_2=\partial_2\gamma_1$.
Hence, periodicity gives
\begin{align}
    \partial_r\int_0^{2\pi}\gamma_2(r,\theta)\,\dd\theta &= \int_0^{2\pi}\partial_2\gamma_1(r,\theta)\,\dd\theta = 0. \label{eq:hole_period_radial_independence}
\end{align}
Thus, the normalized circulation $c\coloneq(2\pi)^{-1}\int_0^{2\pi}\gamma_2(r,\theta)\,\dd\theta$ is independent of $r$.

Since $\dd_1\gamma=0$ and, as mentioned before, every closed curve $C$ is homotopic to an integer number $n[C]$ of traversals of the circle with $r=a$, we have
\begin{equation}
    \oint_C \gamma = n[C] \left( \int_{0}^{2\pi} \gamma_2(a,\theta) \dd{\theta} \right) = 2\pi n[C] c.
\end{equation}
This shows $\oint_C (\gamma - c \dd{\theta}) = 0$ for every closed curve $C$, implying that $\gamma - c \dd{\theta} = \dd_0 \phi$ for some scalar function $\phi$ on $M$.
It is also manifest that one-forms in $\operatorname{Ker} \dd_1$ with different values of $c$ are not equivalent, because adding $\dd_0\phi$ does not change the integral along a closed curve.
Therefore, we obtain $[\dd \theta] \neq 0$ and
\begin{align}
    \mathcal{H}_{\mathrm{dR}}^1 &= \mathbb{R} [\dd \theta] \cong \mathbb{R}. \label{eq:hole_first_de_Rham_cohomology}
\end{align}
The isomorphism is explicitly given by $[\gamma]\mapsto(2\pi)^{-1}\oint_{C_1}\gamma=c$.
It can also be checked that $[\dd \theta] \in \overline{\mathcal{H}}_{\mathrm{dR}}^1$ as follows:
\begin{align}
    \begin{split}
        \|D\, \dd \theta\|_{\rho_t}^2 &= \int_M\frac{\rho_t}{r}\, \dd r\, \dd\theta\\
                                      &\leq \frac{D}{a^2}\int_M\rho_t D^{-1} r\, \dd r\, \dd\theta\\
                                      &=\frac{D}{a^2}<\infty.
    \end{split}
\end{align}

\section{Details of the instantaneous current and its fluctuation}\label{sec:details_instantaneous_current_fluctuation}
In this appendix, we derive the expressions for the instantaneous current $j_{\zeta}$ and its fluctuation $\mathcal{D}_{\zeta}$ used in Sec.~\ref{sec:Projective_TUR}.
The Fokker--Planck equation~\eqref{eq:Fokker--Planck} corresponds to the overdamped Langevin equation~\cite{Cai2024-oe}
\begin{equation}
    \dd x^{\mu}(t) = \left(K^{\mu \nu} F_{\nu} + \frac{1}{2} R^{\mu}{}_{a} \nabla_{\nu} R^{\nu}{}_{b} \delta^{ab}\right) \dd t + R^{\mu}{}_{a} \circ (\dd W_t)^{a},
    \label{eq:Langevin_Stratonovich}
\end{equation}
where $R^{\mu}{}_{a}$ is the noise amplitude satisfying $R^{\mu}{}_a R^{\nu}{}_b \delta^{ab} = 2 D^{\mu \nu}$,
$\circ$ denotes the Stratonovich product,
and $(\dd W_t)^{a}$ is the Wiener increment satisfying $\langle (\dd W_t)^{a} \rangle = 0$, $\langle (\dd W_t)^{a} (\dd W_t)^{b} \rangle = \delta^{ab}\, \dd t$, and $\langle (\dd W_t)^a (\dd W_s)^b \rangle = 0$ for $t \neq s$.
Here, the indices $a$ and $b$ label the independent Wiener processes.
The second term in the drift is required for consistency with the Fokker--Planck equation~\eqref{eq:Fokker--Planck}~\cite{Cai2024-oe}.

In It\^{o} form, Eq.~\eqref{eq:Langevin_Stratonovich} reads
\begin{align}
    \begin{split}
        \dd x^{\mu}(t) &= \left[K^{\mu\nu}F_{\nu}+\frac{1}{\sqrt{\abs{D^{-1}}}}\partial_{\nu} \left(\sqrt{\abs{D^{-1}}}\,D^{\mu\nu}\right)\right]\dd t\\
                      &\phantom{=} +R^{\mu}{}_{a}\,(\dd W_t)^{a},
    \end{split}
\end{align}
and $\zeta_\mu\circ\dd x^\mu(t)=\zeta_\mu\,\dd x^\mu(t)+D^{\mu\nu}\partial_\nu\zeta_\mu\,\dd t$.
Hence,
\begin{equation}
    \begin{split}
        J_{\zeta}[t,t+\tau] &= \int_t^{t+\tau}\zeta_{\mu}(x(s), s) \circ \dd x^{\mu}(s)\\
        &=\left[\zeta_{\mu}K^{\mu\nu}F_{\nu}+\nabla_{\nu}(D^{\nu\mu}\zeta_{\mu})\right]\tau\\
        &\phantom{=} +\zeta_{\mu}R^{\mu}{}_{a}\,\Delta W^{a}+o(\tau),
    \end{split}
\end{equation}
where $\Delta W^a\coloneq W^a_{t+\tau}-W^a_t$, the coefficients are evaluated at $(x(t),t)$, and the
omitted terms contribute to the mean and the variance only at $o(\tau)$.
Averaging and integrating by parts, we obtain
\begin{equation}
    \begin{split}
        j_{\zeta} &= \lim_{\tau \to 0}\frac{\langle J_{\zeta}[t,t+\tau]\rangle}{\tau}\\
        &=\int_M\left(\zeta_{\mu}K^{\mu\nu}F_{\nu}\rho_t-\zeta_{\mu}D^{\mu\nu}\partial_{\nu}\rho_t\right) \mathrm{dvol}_{D^{-1}}\\
        &=\langle D\zeta,v \rangle_{\rho_t}.
    \end{split}
\end{equation}
Since $\langle\Delta W^a\Delta W^b\rangle=\delta^{ab}\tau$ and $\langle J_\zeta[t,t+\tau]\rangle^2=O(\tau^2)$,
we also obtain $\mathrm{Var}[J_{\zeta}[t,t+\tau]]=2\|D\zeta\|_{\rho_t}^2\,\tau+o(\tau)$.

Thus, the instantaneous fluctuation of the current is given by
\begin{equation}
    \mathcal{D}_{\zeta} \coloneq \lim_{\tau \to 0} \frac{\mathrm{Var}[J_{\zeta}[t, t+\tau]]}{2 \tau} = \|D \zeta\|_{\rho_t}^2.
    \label{eq:instantaneous_fluctuation}
\end{equation}

The Cauchy--Schwarz inequality for the inner product~\eqref{eq:inner_product} then gives
\begin{align}
    \begin{split}
        (j_{\zeta})^2 &= \langle D \zeta, v\rangle_{\rho_t}^2\\
                      &\leq \|D \zeta\|_{\rho_t}^2 \|v\|_{\rho_t}^2\\
                      &= \mathcal{D}_{\zeta} \sigma.
    \end{split}
\end{align}
This is the short-time TUR~\eqref{eq:short-time_TUR} for Riemannian manifolds~\cite{Miller2025-hl}.

\bibliography{ref}
\end{document}